\documentclass[prl,aps,twocolumn,footinbib,superscriptaddress,notitlepage,10pt]{revtex4-2}
\usepackage[T1]{fontenc}
\usepackage{amsmath}
\usepackage{amssymb}
\usepackage{graphicx}
\usepackage{dcolumn}
\usepackage{enumerate}
\usepackage{bm}
\usepackage{xcolor}
\usepackage{comment}
\usepackage{subfigure}
\usepackage{breqn}
\usepackage{braket}
\usepackage{hyperref}
\hypersetup{colorlinks=true, citecolor=blue, urlcolor=blue, linkcolor=blue}

\makeatletter
\let\cat@comma@active\@empty
\makeatother

\begin{document}
\title{A simple route to Heisenberg-limited sensing beyond weak static signals}
\author{Anjun Chu}
\email{anjunchu@uchicago.edu}
\affiliation{Pritzker School of Molecular Engineering, University of Chicago, Chicago, Illinois 60637, USA}
\author{Martin Koppenh\"{o}fer}
\affiliation{Fraunhofer Institute for Applied Solid State Physics IAF, Tullastr.~72, 79108 Freiburg, Germany}
\author{Aashish A. Clerk}
\email{aaclerk@uchicago.edu}
\affiliation{Pritzker School of Molecular Engineering, University of Chicago, Chicago, Illinois 60637, USA}
\date{\today}

\begin{abstract}
Spin squeezing is a powerful resource for quantum-enhanced metrology, but its high sensitivity to small, static signals is usually viewed as incompatible with more general sensing tasks involving a large dynamic range, or truly broadband, time-dependent signals. 
Here we propose a continuous sensing protocol that extends cavity-based dissipative spin squeezing to address these more challenging regimes. 
Rather than the usual approach of separating squeezed-state preparation from signal interrogation, we 
combine these steps: signal acquisition and dissipative squeezing occur simultaneously.  Information is extracted through continuous monitoring of the emitted light via a simple homodyne measurement.
For quasi-static signals, our scheme produces a family of parameter-dependent spin-squeezed steady states, enabling quantum-enhanced estimation over an extended dynamic range with sensitivity near the $\pi$-corrected Heisenberg limit. 
For weak time-dependent signals, the same sensing framework provides broadband quantum-enhanced sensitivity for waveform estimation with Heisenberg scaling. 
Our results establish dissipative spin squeezing as a dynamical sensing resource rather than solely a state-preparation tool, providing a unified approach to continuous quantum sensing beyond local estimation of static parameters.
\end{abstract}

\maketitle

{\it Introduction.}---Spin squeezing is one of the central resources for quantum-enhanced phase and frequency measurements~\cite{Wineland1992,Kitagawa1993,Ma2011,Pezze2018}, by redistributing quantum fluctuations between collective spin quadratures.
In recent years, proof-of-principle demonstrations have been reported in a wide range of platforms \cite{Leroux2010,Schleier-Smith2010,Cox2016a,Hosten2016a,Pedrozo-Penafiel2020,Robinson2024,Cooper2024,Riedel2010,Gross2010,Lucke2011,Eckner2023,Bornet2023,Franke2023,Hines2023,Wu2025}.
In parallel, parameter estimation using continuously monitored systems has attracted growing interest~\cite{Gammelmark2013,Tsang2013,Gammelmark2014,Catana2015,Albarelli2017,Ilias2022,Yang2023,Lee2025,Mattes2025,Yang2026}.
Unlike standard prepare-and-measure protocols, continuous sensing extracts information from a monitored dissipative environment while the external signal acts on the system, offering a distinct quantum-enhanced paradigm.

Most studies of squeezing-enhanced metrology and continuous sensing in spin systems, however, have focused on the conventional setting where the unknown signal is assumed to be a weak and static perturbation around a known operating point. 
This setting has provided valuable insights into quantum-enhanced precision, but it does not fully capture the demands of many relevant sensing tasks. 
In practice, the signal of interest might be quasi-static but have an appreciably large initial uncertainty (i.e., a wide prior distribution); this is the standard situation in, e.g., the stabilization of atomic clocks~\cite{Leroux2017,Kaubruegger2021,Kielinski2025,Liu2025,Direkci2026}.
Conversely, the signal might be weak but time-dependent, covering a wide frequency band.  This is the general setting for waveform estimation and noise spectroscopy~\cite{Clerk2010,Tsang2011,Miao2017,Gardner2024,Gardner2025b}.
A quantum advantage for these more general tasks requires more than just enhancing the sensitivity to an infinitesimal, static parameter.

\begin{figure}[t]
    \centering
    \includegraphics[width=1.0\columnwidth]{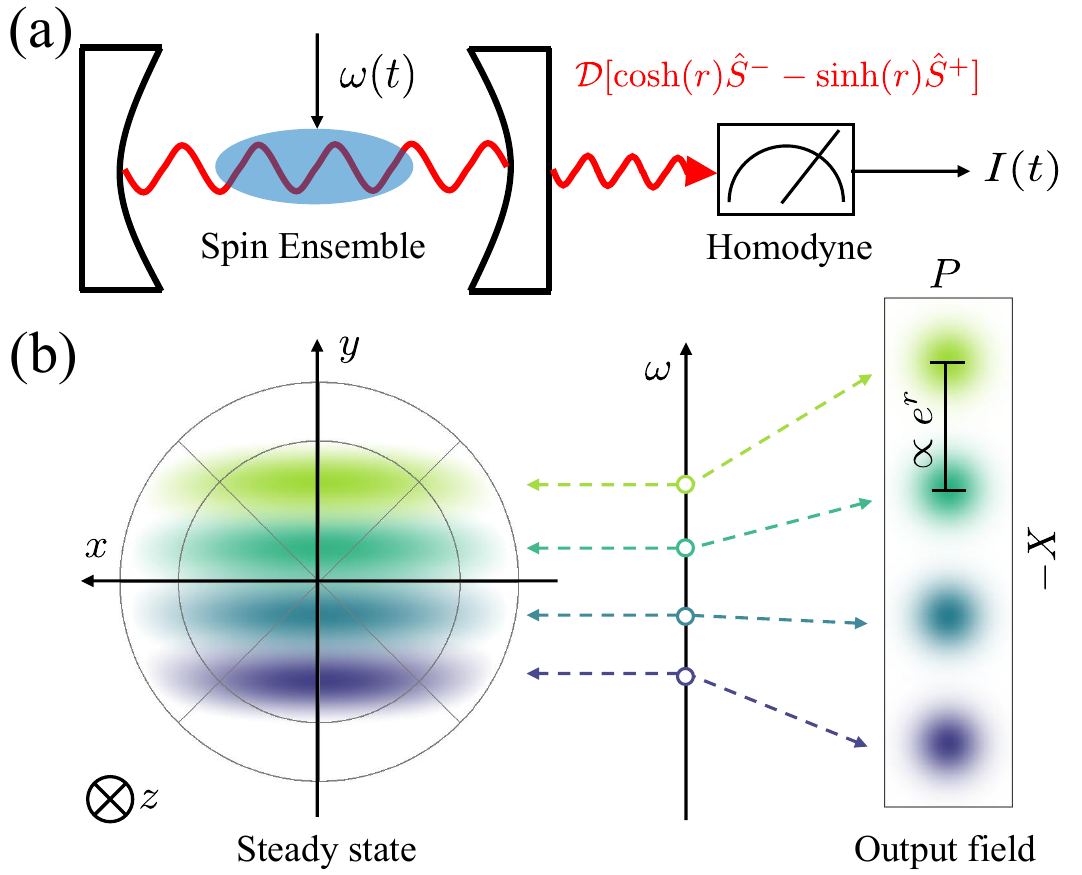}
    \caption{\textbf{Schematic of dissipative spin squeezing for continuous quantum sensing.} (a) We engineer dissipative spin-squeezing dynamics for a single spin ensemble inside an optical cavity (see text). The external coherent signal $\omega(t)$ is applied to the spin ensemble along with the dissipative dynamics, which is monitored via continuous homodyne detection (current $I(t)$). (b) If $\omega(t)$ takes a static value, the system relaxes into a squeezed steady state with a displacement proportional to the value $\omega$. Different values of $\omega$ are shown by different colors. These steady states are mapped to different photon coherent states (approximately) in the output field. Spin squeezing is thus converted into an amplification $\propto e^r$ of the output-field displacement.}
    \label{fig:scheme}
\end{figure}

Here we propose a continuous sensing scheme that tailors dissipative spin squeezing~\cite{Agarwal1989,Agarwal1990,Agarwal1994,Kuzmich1997,Parkins2006,Krauter2011,DallaTorre2013,Bai2021,Groszkowski2022,Guti2023,Barberena2024a,Mamaev2025,Chu2025,Kaubruegger2025} for both the above sensing tasks.
The key idea is to incorporate the signal $\omega(t)$ directly into the dissipative spin-squeezing dynamics, and extract the signal continuously from the homodyne measurement record.
This is distinct from conventional spin-squeezing protocols that separate state preparation, interrogation, and readout.
Our scheme also differs strongly from works studying continuous frequency monitoring via QND measurement \cite{Shankar2019a,Amoros-Binefa2025,Amoros-Binefa2025a,Duan2025}, since it naturally combines unconditional spin squeezing with built-in signal amplification.
This combination provides strong resilience to experimental imperfections such as measurement inefficiency.  

For quasi-static signals over a broad prior range, our scheme produces a continuous family of parameter-dependent squeezed steady states that provides large dynamic range, allowing us to achieve sensitivity near the $\pi$-corrected Heisenberg limit (HL)~\cite{Berry2000,Gorecki2020,Kielinski2025}.
This is a new experimental route to large-dynamic-range HL-sensing, simpler than carefully tailored unitary schemes \cite{Berry2000,Combes2005,Kaubruegger2021,Kielinski2025,Liu2025,Direkci2026}. 
For weak time-dependent signals, the monitored dissipative dynamics also provides a broadband response, leading to Heisenberg-scaling waveform estimation over a fixed bandwidth.

{\it System.}---We consider an ensemble of $N$ two-level atoms trapped inside an optical cavity. 
The spin ensemble couples via an operator $\hat{L}$ to the cavity input and output fields, i.e., bosonic operators $\hat{b}_{\rm in}$ and $\hat{b}_{\rm out}$, via the input-output relation~\cite{Clerk2010,Gardiner2010}, $\hat{b}_{\rm out} = -i\hat{L} + \hat{b}_{\rm in}$.
As proposed in cavity QED systems and other hybrid quantum systems \cite{Agarwal1989,Agarwal1990,Agarwal1994,Kuzmich1997,DallaTorre2013,Bai2021,Groszkowski2022,Guti2023,Barberena2024a}, one can engineer the following quantum jump operator $\hat{L}$ after adiabatic elimination of the cavity dynamics (see Fig.~\ref{fig:scheme}(a) and End Matter),
\begin{equation}
    \hat{L} = \sqrt{\frac{2\Gamma}{N}}\Big(\cosh(r)\hat{S}^{-}-\sinh(r)\hat{S}^{+}\Big).
    \label{eq:dissipator}
\end{equation}
Here we introduce the collective spin operators $\hat{S}^{\pm}=\hat{S}^x \pm i\hat{S}^y$ with $\hat{S}^{x,y,z}=\frac{1}{2}\sum_{j=1}^N\hat{\sigma}^{x,y,z}_j$, where $\hat{\sigma}^{x,y,z}_j$ denote Pauli matrices acting on the $j$th spin.
The resulting dissipative dynamics (i.e., a Lindbladian with jump operator $\hat{L}$) can lead to steady-state spin squeezing, with the amount of squeezing controlled by the parameter $r>0$.
Unlike conditional squeezing generated by QND measurement \cite{Braginsky1980,Braginsky1996,Kuzmich1998,Schleier-Smith2010,Cox2016a,Hosten2016a,Shankar2019a,Rossi2020,Barberena2024,Caprotti2024,Amoros-Binefa2025,Amoros-Binefa2025a,Duan2025}, the squeezing here is {\it unconditional}, i.e., not contingent on a measurement record.
The dissipative steady state is a spin-squeezed state 
pointing in the $-z$ direction with a reduced variance in $\hat{S}^y$ (see Fig.~\ref{fig:scheme}(b)).  
It thus has enhanced sensitivity to rotations generated by $\hat{S}^x$.
In the regime $Ne^{-2r}\gtrsim 1$, the dissipator strength $\Gamma$ is approximately the relaxation rate of the system independent of $N$ and $r$ \footnote{See Supplemental Material at [URL will be inserted by publisher] for details of the analytical derivation of dissipative steady states, and the sensitivity for large quasi-static signals and weak broadband signals}.

For quantum sensing applications, previous works used the dissipator $\hat{L}$ as a state preparation tool for subsequent Ramsey spectroscopy beyond the standard quantum limit (SQL) \cite{DallaTorre2013,Groszkowski2022,Barberena2024a}, or as a way to overcome technical readout noise after a completed Ramsey sequence \cite{Koppenhoefer2023}.
Ref.~\onlinecite{Lee2025} extends the use of $\hat{L}$ for continuous signal acquisition.
Nevertheless, the signal of interest in all these analyses was restricted to being both weak and static.
Here we go beyond this regime, and consider two more challenging sensing tasks involving a signal $\omega(t)$:
1)  estimation of a static or quasi-static $\omega(t)$ that has a large dynamic range (rather than being limited to being infinitesimally near a known fixed value), and 
2)  standard waveform estimation \cite{Tsang2011}, where $\omega(t)$ is time-dependent with an appreciable bandwidth, but assuming the magnitude of $\omega(t)$ is small. 

We propose to directly incorporate the signal $\omega(t)$ into the dissipative spin-squeezing dynamics, so the system evolves under the following Lindblad master equation (see Fig.~\ref{fig:scheme}(a)),
\begin{equation}
    \frac{d}{dt}\hat{\rho} = \mathcal{L}\hat{\rho} = -i\Big[\omega(t)\hat{S}^x,\hat{\rho}\Big]+\mathcal{D}[\hat{L}]\hat{\rho},
    \label{eq:model}
\end{equation}
where $\mathcal{D}[\hat{L}]\hat{\rho} = \hat{L}\hat{\rho}\hat{L}^{\dag}-\{\hat{L}^{\dag}\hat{L},\hat{\rho}\}/2$.
We extract the signal $\omega(t)$ via homodyne detection~\cite{Wiseman2010} of the output field, which is described by the homodyne current operator,  
\begin{equation}
    \hat{I}(t) = -\Big(\hat{b}_{\rm out}(t) + \hat{b}_{\rm out}^{\dag}(t)\Big).
    \label{eq:current}
\end{equation}
Note that we assume the dissipative spin squeezing is engineered via atom-cavity Raman couplings (see End Matter) instead of squeezing the photonic input field, so the input field $\hat{b}_{\rm in}$ is always in the vacuum state \footnote{Schemes based on input squeezed light can also be captured by the same formalism after a Bogoliubov transformation of the input-output relation, but this imposes a stringent requirement on the homodyne detection efficiency.}.

{\it Steady state and homodyne readout.}---To gain intuition into the combined squeezing-plus-signal dynamics, we first consider the exact steady-state solution at a fixed static value of $\omega$ \cite{Agarwal1989,Agarwal1990,Reilly2022}.
Surprisingly, we find that strong steady-state spin squeezing obtained for $\omega = 0$ can be maintained even for non-zero $\omega$ (see Fig.~\ref{fig:scheme}(b)).  Further, the system has a pure steady state if $\omega$ is tuned to one of $N+1$ special quantized values.
These remarkable properties can be understood by introducing a shifted dissipator $\hat{\Sigma}=\cosh(r)\hat{S}^{-}-\sinh(r)\hat{S}^{+}+i\eta\hat{\mathcal{I}}$, where $\eta = N\omega e^r/(2\Gamma)$, and $\hat{\mathcal{I}}$ is the identity operator.
In this way, the Lindblad master equation (Eq.~\eqref{eq:model}) becomes $\frac{d}{dt}\hat{\rho} = (2\Gamma/N)\mathcal{D}[\hat{\Sigma}]\hat{\rho}$, so a pure steady-state solution of this system satisfies $\hat{\Sigma}|\psi_{\rm ss}\rangle=0$. 
One can show that $|\psi_{\rm ss}\rangle$ takes the following form \cite{Note1}:
\begin{equation}
    |\psi_{\rm ss}\rangle \propto e^{\theta\hat{S}^z}|S^y=m\rangle, \quad \mathrm{if}\;\; \frac{\omega}{\Gamma} = \frac{2m}{N}\sqrt{1-e^{-4r}}
    \equiv \frac{\omega_m}{\Gamma}.
    \label{eq:purewave}
\end{equation}
Here we define $e^{2\theta}=\tanh(r)$, and $m$ labels $\hat{S}^y$ eigenstates, taking discrete values $-N/2,-N/2+1,\cdots,N/2$.
At these special quantized values, one can obtain the following exact linear relation \cite{Note1}
\begin{equation}
    \langle\hat{S}^y\rangle_{\rm ss} = \frac{N\omega}{2\Gamma}.
    \label{eq:sy}
\end{equation}

The exact linear relation in Eq.~(\ref{eq:sy}) between the signal $\omega$ and steady-state expectation value $\langle\hat{S}^y\rangle_{\rm ss}$ is a key property enabling our generalized quantum sensing applications. 
For other values of $\omega$, the steady state is a mixed state and can be formally written as $\hat{\rho}_{\rm ss} \propto  (\hat{\Sigma}^{\dag}\hat{\Sigma})^{-1}$.
In the regime $Ne^{-2r}\gtrsim 1$, we show that Eq.~\eqref{eq:sy} typically remains highly accurate for non-quantized values of $\omega$ satisfying $|\omega|/\Gamma < 1$ \cite{Note1}.
As shown in Fig.~\ref{fig:scheme}(b), the dissipative steady state at non-zero $\omega$ is similar to a linear displacement of the spin-squeezed state to non-zero $\langle\hat{S}^y\rangle_{\rm ss}$ values, even in the presence of Bloch-sphere curvature effects.

\begin{figure}[t]
    \centering
    \includegraphics[width=1.0\columnwidth]{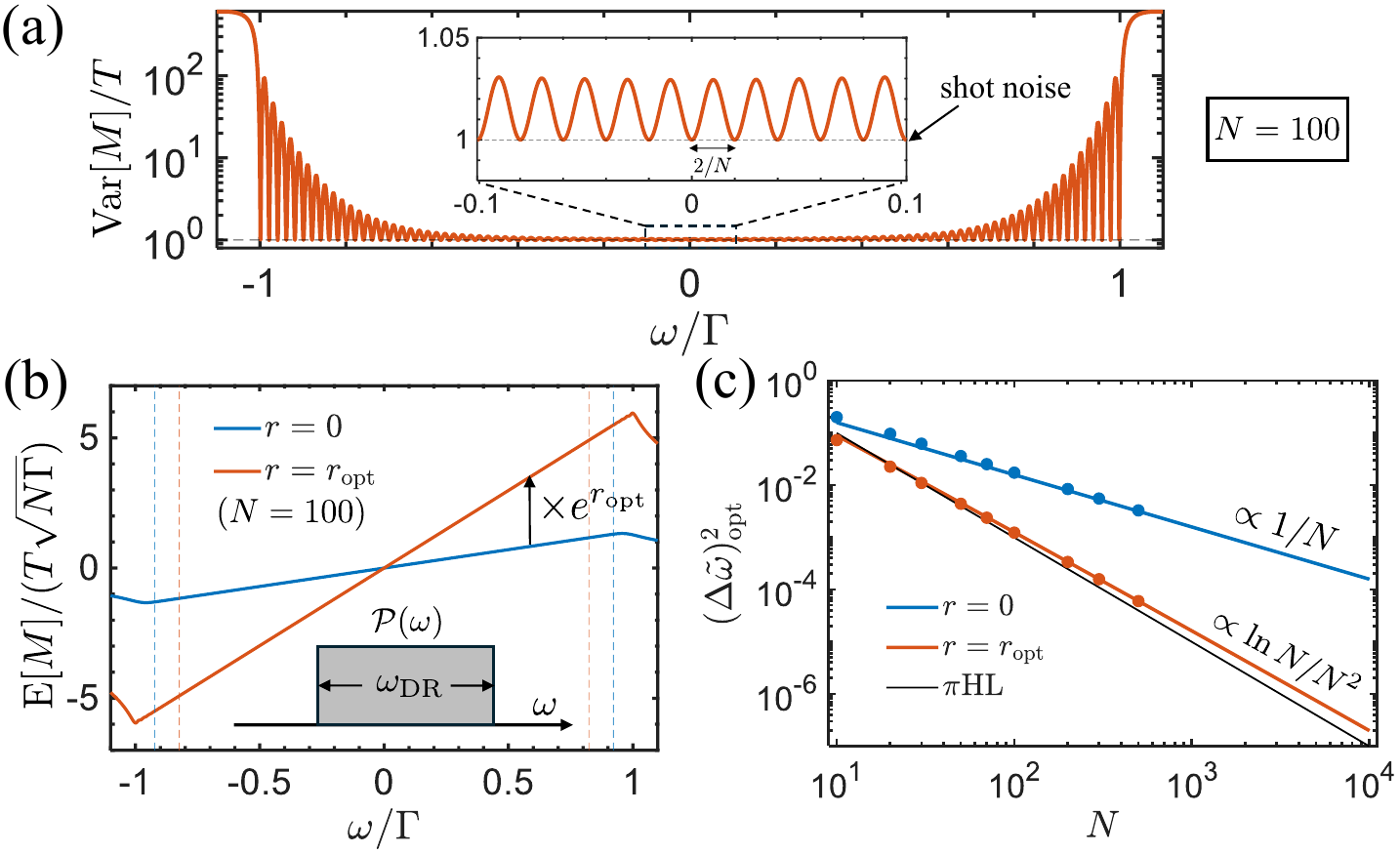}
    \caption{\textbf{Continuous homodyne detection of large quasi-static signals.} (a) Variance of the measurement outcome $M$ for the integrated homodyne current $\hat{M} = \int_0^T \hat{I}(t)dt$ in the large-$T$ limit as a function of $\omega$. We show the case of $r_{\rm opt}=1.4386$ at $N=100$. The inset is a magnification of the region $|\omega|/\Gamma\leq 0.1$. 
    (b) Mean value of the integrated homodyne current in the large-$T$ limit as a function of $\omega$. We compare the $e^{r_{\rm opt}}$ enhancement from $r=0$ to $r_{\rm opt}=1.4386$ at $N=100$. The dashed lines mark the ratio between dynamic range and relaxation rate ($\omega_{\rm DR}/\Gamma$) optimized in (c). The inset shows the uniform prior distribution $\mathcal{P}(\omega)$ over the dynamic range $\omega_{\rm DR}$.
    (c) Scaling of optimal BMSE (dimensionless variance contribution $(\Delta\tilde{\omega})^2$) as a function of atom number $N$. The blue points show exact numerical results optimized over $\Gamma$ with $r=0$, and the orange points show results optimized over both $r$ and $\Gamma$. The blue and orange lines are the analytical results in Eqs.~(\ref{eq:smallr}) and (\ref{eq:optimalr}), respectively. The black line indicates the $\pi$-corrected HL benchmark, $(\Delta\tilde{\omega})^2_{\pi\rm HL}=\pi^2/N^2$.}
    \label{fig:bayesian}
\end{figure}

At this stage, one could perform quantum-enhanced estimation of $\omega$ via a direct measurement of $\hat{S}^y$, whose fluctuations are squeezed.  This is practically challenging, as it requires a measurement resolution that is much better than the projection noise level.  We instead focus on the output homodyne current; this will turn out to be much more forgiving of imperfect measurements.  We find as expected that the average homodyne current is proportional to $\langle \hat{S}^y \rangle$.  More surprising (and welcome) is that this transduction occurs with an effective amplification $\propto e^r$ (see Fig.~\ref{fig:scheme}(b) and Fig.~\ref{fig:bayesian}(b)):
\begin{equation}
    \langle\hat{I}(t)\rangle_{\rm ss} = 2e^r\sqrt{\frac{2\Gamma}{N}}\;\langle\hat{S}^y\rangle_{\rm ss}.
    \label{eq:meancurrent}
\end{equation}

Even more remarkably, the above amplification occurs without any added-noise penalty:  
over a wide range of $\omega$ and $r$, 
the noise of the homodyne current stays near the shot-noise level set by photonic vacuum noise.  This can be quantified via the homodyne auto-correlation function
\begin{equation}
    \begin{aligned}
    C_{II}(\tau) = \delta(\tau) + \mathrm{Tr}\Big(i(\hat{L}-\hat{L}^{\dag})e^{\mathcal{L}|\tau|}\hat{K}_I\Big),
    \end{aligned}
    \label{eq:autocorrelation}
\end{equation}
where $\hat{K}_I=i\hat{L}\hat{\rho}_{\rm ss} -i\hat{\rho}_{\rm ss}\hat{L}^{\dag} - \langle\hat{I}(t)\rangle_{\rm ss}\hat{\rho}_{\rm ss}$ \cite{Note1}.
The first term $\delta(\tau)$ is the intrinsic photon shot noise, and the second term describes the fluctuation transduced from the spin-projection noise. 
If $\omega$ is tuned to $\omega_m$ in Eq.~\eqref{eq:purewave}, the resulting pure steady state leads to exactly shot-noise level output field noise, i.e. $C_{II}(\tau)=\delta(\tau)$. 
This result can be understood by the input-output relation, since the output field $\hat{b}_{\rm out}$ becomes a pure coherent state in this case (see Fig.~\ref{fig:scheme}(b) and Fig.~\ref{fig:bayesian}(a)).
Even for general $\omega$ satisfying $|\omega|/\Gamma<1$ (mixed steady states), we find that the output field noise typically remains close to the shot-noise level for $Ne^{-2r}\gtrsim 1$ \cite{Note1}.
We thus have a means for an effective noiseless amplification of $\omega$, and hence a route to large-dynamic-range sensing beyond the SQL.  

{\it Sensing of large quasi-static signals.}---We now use the above results to rigorously analyze the estimation of a quasi-static signal $\omega$ that is described by a prior distribution $\mathcal{P}(\omega)$ with appreciable width.
For concreteness, we assume $\mathcal{P}(\omega)$ to be a uniform distribution between $-\omega_{\rm DR}/2$ and $\omega_{\rm DR}/2$ (see the inset of Fig.~\ref{fig:bayesian}(b)), with $\omega_{\rm DR}$ the dynamic range.
We define the measurement observable as the integrated homodyne current $\hat{M}=\int_0^T\hat{I}(t) dt$ in the large-$T$ limit ($T\gg 1/\Gamma$), and use $M$ to denote the measurement outcome for operator $\hat{M}$. 
For a given value of $\omega$, the measurement precision is characterized by the mean squared error (MSE) between the estimator $\omega_{\rm est}(M)$ and the actual parameter $\omega$, $\epsilon(\omega) = \int dM [\omega-\omega_{\rm est}(M)]^2  p(M|\omega)$,
where $p(M|\omega)$ is the conditional probability to observe measurement outcome $M$ for a given $\omega$.
To characterize the measurement precision for the whole dynamic range, we define the Bayesian mean squared error (BMSE) \cite{Macieszczak2014,Jarzyna2015} as $(\Delta\omega)^2 = \int d\omega \epsilon(\omega) \mathcal{P}(\omega)$.

In our case, Eqs.~\eqref{eq:meancurrent}--\eqref{eq:autocorrelation} yield $E[M]/T = \langle\hat{I}(t)\rangle_{\rm ss}$ and $\mathrm{Var}[M]/T = \int_{-\infty}^{\infty}C_{II}(\tau)d\tau$ in the large-$T$ limit. Examples of how $\mathrm{E}[M]$ and $\mathrm{Var}[M]$ depend on $\omega$ are shown in Fig.~\ref{fig:bayesian}(b) and Fig.~\ref{fig:bayesian}(a). 
The linear relation in Eq.~(\ref{eq:sy}) suggests using an estimator $\omega_{\rm est}(M) = bM$ with $bT = e^{-r}\sqrt{\Gamma/(2N)}$, which we find is near-optimal. 
Plugging this into the BMSE, we have
\begin{equation}
    (\Delta\omega)^2 \approx (\Delta\tilde{\omega})^2\frac{\omega_{\rm DR}}{2\pi T}, 
    \,\,\,
    (\Delta\tilde{\omega})^2 = 
    \frac{2\pi Tb^2}{\omega_{\rm DR}}
    \int d\omega \mathcal{P}(\omega)\mathrm{Var}[M]_{\omega}
    \label{eq:bmsescale}
\end{equation}
where $(\Delta\tilde{\omega})^2$ is the dimensionless variance contribution to the BMSE.
We have dropped here the bias contribution to the BMSE as this term is negligible in the regime of interest $1\ll\omega_{\mathrm{DR}}T\ll N^2$ \cite{Note1}.
In this regime, we expect the BMSE to scale as $1/T$ as one is effectively making repeated uncorrelated measurements; $\Delta \tilde{\omega}$ will thus be independent of $T$ in this limit.  
Our focus in what follows will be on the scaling with atom number $N$, and whether this can exceed SQL scaling of $(\Delta\tilde{\omega})^2 \propto 1/N$.

Given a fixed dynamic range $\omega_{\rm DR}$, we optimize the long-time BMSE over the squeezing parameter $r$ and the relaxation rate (i.e., dissipator strength) $\Gamma$. 
If $e^{2r}\ll N$, the optimal relaxation rate is $\Gamma\approx \omega_{\rm DR}/2$, and it is safe to take $\mathrm{Var}[M]/T\approx 1$.  This yields:
\begin{equation}
    (\Delta\tilde{\omega})^2 \approx \frac{\pi}{2N}e^{-2r}.
    \label{eq:smallr}
\end{equation}
This suggests that the BMSE improves as we increase $r$.  This improvement continues until the excess spin-induced homodyne noise for $\omega \neq \omega_m$ becomes non-negligible, which occurs near $e^{2r}\sim N$. 
The optimal choice of $r$ (labeled by $r_{\rm opt}$) and $\Gamma$ yields \cite{Note1}
\begin{equation}
    (\Delta\tilde{\omega})^2_{\rm opt}\approx \frac{\pi}{2N^2}\Big(\ln N +3.3\Big).
    \label{eq:optimalr}
\end{equation}

Eq.~\eqref{eq:optimalr} is a central result of this work.  
As shown in Fig.~\ref{fig:bayesian}(c), the BMSE exhibits Heisenberg scaling in $N$ up to a logarithmic factor and is comparable to the $\pi$-corrected HL benchmark~\cite{Berry2000,Gorecki2020,Kielinski2025}, $(\Delta\tilde{\omega})^2_{\pi \rm HL}=\pi^2/N^2$ (see End Matter for clarification).  
For $N=10^2\sim 10^4$, we have $(\Delta\tilde{\omega})^2_{\rm opt}/(\Delta\tilde{\omega})^2_{\pi \rm HL}=1\sim 2$, implying that we reach a sensitivity similar to the $\pi$-corrected HL using a protocol and setup that is far simpler than standard prepare-then-measure protocols \cite{Berry2000,Combes2005,Kaubruegger2021,Kielinski2025,Liu2025,Direkci2026}, which require one to prepare complex non-classical states and/or perform non-trivial measurements.

\begin{figure}[t]
    \centering
    \includegraphics[width=1.0\columnwidth]{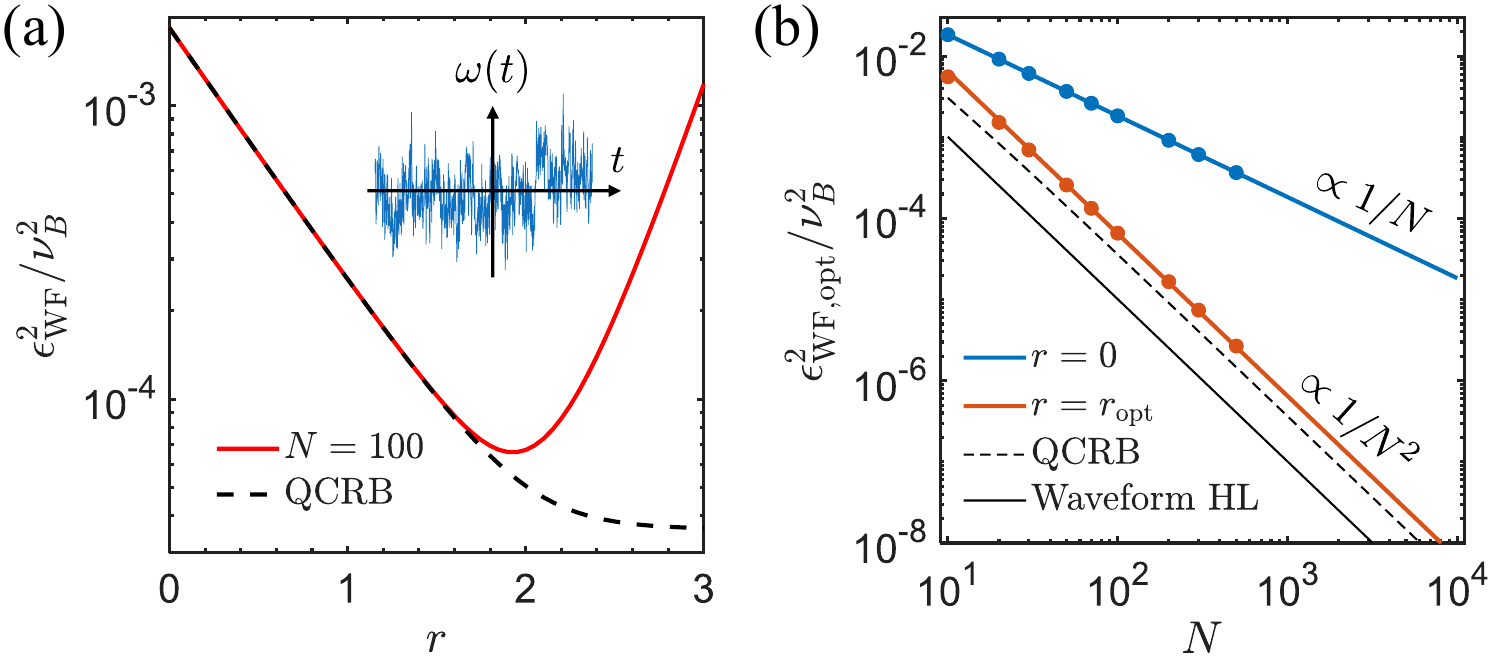}
    \caption{\textbf{Continuous homodyne detection of weak broadband signals.} (a) Waveform estimation error $\epsilon^2_{\rm WF}$ with optimized relaxation rate $\Gamma$ and a scan of squeezing strength $r$, in comparison with the QCRB. The inset illustrates an example of the broadband waveform $\omega(t)$. (b) Scaling of optimal waveform estimation error $\epsilon^2_{\rm WF, opt}$ as a function of atom number $N$. The blue points show exact numerical results optimized over $\Gamma$ with $r=0$, and the orange points show results optimized over both $r$ and $\Gamma$. The blue and orange lines are the analytical results in Eqs.~(\ref{eq:waveformsmall}) and (\ref{eq:waveformeven}), respectively. We compare these results with the optimal QCRB for our system and the linear-response waveform HL.}
    \label{fig:linearresponse}
\end{figure}

{\it Sensing of weak broadband signals.}---The second extended sensing scenario we consider is waveform estimation (see the inset of Fig.~\ref{fig:linearresponse}(a)), i.e., estimating a time-dependent signal $\omega(t)$  in the infinitesimal-signal limit.
We assume $\omega(t)$ is band limited, with non-zero spectral content only at frequencies $\nu\in [-\nu_B,\nu_B]$.
We characterize the measurement precision of the full waveform using $\epsilon^2_{\rm WF} = \frac{1}{T}\int_0^T dt\,\mathrm{E}[|\omega(t)-\omega_{\rm est}(t)|^2]$, which is the time-averaged MSE between the full waveform and the linear estimator $\omega_{\rm est}(t)$ using the information in the homodyne current record $I(t)$ over the full interval $t\in[0,T]$.
In the large-$T$ limit ($T\gg 1/\nu_B$), we have $\epsilon^2_{\rm WF} = 2\int_{0}^{\nu_B}\frac{d\nu}{2\pi} \mathrm{E}[|\omega(\nu)-\omega_{\rm est}(\nu)|^2]$.
Here, $\omega(\nu)$ and $\omega_{\rm est}(\nu)$ are the Fourier transforms of $\omega(t)$ and $\omega_{\rm est}(t)$, respectively.

For weak signals, one can interpret our system as a linear amplifier~\cite{Clerk2010} near the operating point $\omega=\omega_m$, where $\omega_m$, given by Eq.~(\ref{eq:purewave}), is an added DC control field ($m=0$ for even $N$ and $m=\pm 1/2$ for odd $N$) to ensure a pure steady state when the signal waveform is absent.
We then apply standard linear response theory to describe the effects of the waveform $\omega(t)$ coupled to system input operator $\hat{F}$ (in our case $\hat{F}=\hat{S}^x$). 
This allows us to view the homodyne current record $I(t)$ as a classical stochastic process \cite{Clerk2010}. After subtracting the operating-point mean current, one has in the frequency domain,
\begin{equation}
    I(\nu) = \chi_{IF}(\nu)\omega(\nu) + \xi(\nu),
    \label{eq:homocurrent}
\end{equation}
where $\chi_{IF}(\nu)$ is the detector gain given by the Kubo formula \cite{Clerk2010}, $\chi_{IF}(\nu) = -i\int_0^{\infty} d\tau e^{-i\nu \tau} \langle \big[\hat{I}(t+\tau),\,\hat{S}^x(t)\big]\rangle_{\rm ss}$.
Here, $\xi(\nu)$ denotes the zero-mean stationary noise of the unperturbed homodyne record, with power spectral density (PSD) $S_{II}(\nu)=1$ at the operating point $\omega=\omega_m$.

Based on Eq.~(\ref{eq:homocurrent}), one can construct the optimal unbiased linear waveform estimator as $\omega_{\rm est}(\nu) = I(\nu)/\chi_{IF}(\nu)$ for $|\nu|\;\leq \nu_B$ and $\omega_{\rm est}(\nu)=0$ for $|\nu|\;> \nu_B$.  
The waveform estimation error becomes
\begin{equation}
    \epsilon^2_{\rm WF} = 2\int_0^{\nu_B}\frac{d\nu}{2\pi}S_{\rm imp}(\nu), \quad S_{\rm imp}(\nu) = \frac{S_{II}(\nu)}{|\chi_{IF}(\nu)|^2},
    \label{eq:waveformerr}
\end{equation}
where $S_{\rm imp}(\nu)$ is the standard imprecision noise spectral density \cite{Clerk2010}. 
For completeness, within the same linear measurement model, Eq.~\eqref{eq:waveformerr} is also recovered as the formal high-in-band-SNR limit of Wiener filtering \cite{Oppenheim2017} for a stochastic waveform with known PSD \cite{Tsang2011}.

As discussed in Refs.~\cite{Clerk2010,Tsang2011,Miao2017}, linear amplifiers have constraints on their quantum noise due to the Heisenberg uncertainty principle, leading to a bound on the backaction-imprecision noise product at each frequency,
\begin{equation}
    S_{\rm imp}(\nu)S_{FF}(\nu)\geq \frac{1}{4}.
    \label{eq:spectral_bound}
\end{equation}
Here, $S_{FF}(\nu)$ is the backaction noise spectral density, defined by $S_{FF}(\nu) = \mathrm{Re}\int_0^{\infty}d\tau e^{-i\nu \tau}\langle\{\hat{S}^x(t+\tau),\hat{S}^x(t)\}\rangle_{\rm ss}$ in our case, given $\langle\hat{S}^x\rangle_{\rm ss}=0$. 
Eq.~(\ref{eq:spectral_bound}) is also related to the quantum Cramér–Rao bound (QCRB) for waveform estimation \cite{Tsang2011,Miao2017}, i.e., the lower bound on the estimation error of a  waveform that couples to a system input operator $\hat{F}=\hat{S}^x$.  The waveform QCRB takes the form $\epsilon_{\rm WF,QCRB}^2 = 2\int_0^{\nu_B}\frac{d\nu}{2\pi}[4S_{FF}(\nu)]^{-1}$.
Using the sum rule $\mathrm{Var}(\hat{S}^x)_{\rm ss} = \int_{-\infty}^{\infty}\frac{d\nu}{2\pi} S_{FF}(\nu)$, one can obtain the linear-response waveform HL independent of system design,
\begin{equation}
    \epsilon_{\rm WF}^2 \geq \frac{\nu_B^2}{4\pi^2}\frac{1}{\mathrm{Var}(\hat{S}^x)_{\rm ss}}\geq \frac{\nu_B^2}{\pi^2N^2}.
    \label{eq:waveformHL}
\end{equation}
A related but distinct waveform HL for optical-phase signals has been established in terms of photon flux \cite{Berry2013,Berry2015}.
Note that Eq.~(\ref{eq:waveformHL}) is independent of the probe time $T$.
While increasing time generically improves sensitivity, it also increases the number $\sim \nu_B T$ of resolvable frequency components we are trying to estimate, leading to a $T$-independent result. 

In Fig.~\ref{fig:linearresponse}(a), we compare the waveform estimation error $\epsilon^2_{\rm WF}$ with the QCRB $\epsilon_{\rm WF,QCRB}^2$.
We optimize the relaxation rate $\Gamma$ and scan the squeezing strength $r$.
For $e^{2r}\ll N$, one can obtain \cite{Note1}
\begin{equation}
    \epsilon^2_{\rm WF} \approx \frac{\nu_B^2}{\sqrt{3}\pi N}e^{-2r},
    \label{eq:waveformsmall}
\end{equation}
which saturates the QCRB.
As we increase $r$, one can reach the optimum at a finite $r$, since the Bloch sphere curvature at large $r$ leads to a reduction of $\chi_{IF}(\nu)$, which gives \cite{Note1}
\begin{equation}
    \epsilon^2_{\rm WF, opt} \approx  0.65\frac{\nu_B^2}{N^2}.
    \label{eq:waveformeven}
\end{equation}
In Fig.~\ref{fig:linearresponse}(b), we show that the optimal waveform estimation error $\epsilon^2_{\rm WF, opt}$ is approximately $1.8\times$ the optimal QCRB for our system and $6.4\times$ the waveform HL.

{\it Experimental considerations.}---Here we briefly discuss the effects of experimental imperfections on our scheme. 
A homodyne detection efficiency $q<1$ suppresses the mean homodyne current $\langle\hat{I}(t)\rangle_{\rm ss}$ by a factor of $\sqrt{q}$, while the homodyne noise is still near the shot-noise level.
We thus expect a constant-factor reduction of sensitivity while maintaining the Heisenberg scaling of atom number $N$.
For unwanted single-particle dissipation, we provide a detailed analysis in the End Matter.
Although unwanted dissipation complicates the analysis in the large-$T$ limit, our numerical results for finite-time measurements with resets, up to $N=100$, approximately follow $N(\Delta\tilde{\omega})^2_{\rm opt}\propto (N\mathcal{C}_0)^{-0.65}$ and $N\epsilon^2_{\rm WF, opt}/\nu_B^2\propto (N\mathcal{C}_0)^{-0.54}$, where $\mathcal{C}_0$ is the single-particle cooperativity.
Nevertheless, these results demonstrate the robustness of quantum enhancement for both types of signals. 

{\it Conclusion and outlook.}---In summary, we establish engineered dissipation as a versatile resource for sensing beyond the conventional local and static regime.
By incorporating the external signal into the dissipative spin-squeezing dynamics, and extracting information from a continuous homodyne record, we demonstrate Heisenberg-scaling sensitivity for both large quasi-static signals and weak broadband signals.
A natural generalization of our framework is to combine the continuous measurement record with adaptive estimation and feedback, and extend the scheme to signals that are simultaneously non-perturbative and time-dependent.

\begin{acknowledgments}
We thank James Gardner, Monika Schleier-Smith, and Jacob Covey for many useful discussions.
This work was primarily supported by the DOE Q-NEXT Center (Grant No.~DOE 1F-60579) and the Army Research Office (Grant No. W911NF-25-1-0261). A. A. C. acknowledges support from the Simons Foundation (Grant No. 669487, A. A. C.).
M.\ K.\ acknowledges funding from the European Union’s HORIZON Europe research and innovation program via project SPINUS (Grant No.\ 101135699).

\textit{AI statement.}---The main idea, concept and calculations were developed solely by the authors. 
GPT-6 Astra was used to check mathematical proofs and to speed up numerical calculations. 
All text in the manuscript was written by the authors, although GPT-6 Astra was used to catch typos. 
The authors take full responsibility for the content of the work.
\end{acknowledgments}

\bibliography{reference}

\newpage
\onecolumngrid
\section*{End Matter}
\twocolumngrid

{\it Clarification of the $\pi$-corrected HL.}---We distinguish two related uses of the $\pi$-corrected HL for frequency estimation. Both are rooted in the asymptotic Bayesian phase estimation limit $(\Delta\phi)^2_{\pi \rm HL}=\pi^2/N^2$~\cite{Berry2000,Gorecki2020,Kielinski2025}:

(i) Clock-metrology convention. In the Bayesian descriptions of atomic clocks~\cite{Kaubruegger2021,Kielinski2025}, frequency estimation is converted into phase estimation by integration over the Ramsey dark time. 
The phase-slip constraint sets the maximum Ramsey dark time $t_{\rm max}=2\pi/\omega_{\rm DR}$, and the total probe time $T$ can be split into repetitions of Ramsey sequences of duration $t_{\rm max}$. 
Using this limited Ramsey dark time, i.e., $\phi = \omega t_{\rm max}$, the $\pi$-corrected HL becomes $(\Delta\tilde{\omega})^2_{\pi \rm HL}=\pi^2/N^2$, and the corresponding BMSE is given by $(\Delta \omega)^2_{\pi \rm HL}\approx (\Delta\tilde{\omega})^2_{\pi \rm HL}\omega_{\rm DR}/(2\pi T)$. 
This clock-motivated convention is used for the $\pi$-corrected HL comparisons in the main text.
Note that it is not necessarily a lower bound on the BMSE of our scheme. 

(ii) Ultimate Bayesian limit. A different question is the minimum BMSE for frequency estimation if optimization over all possible quantum controls within a total probe time $T$ is allowed \cite{Gorecki2020}.
Setting $\phi=\omega T$, the $\pi$-corrected HL becomes $(\Delta \omega)^2_{\pi \rm HL} = \pi^2/(N^2T^2)$.
Similar to Ref.~\onlinecite{Sergeevich2011}, we now outline a possible extension of our scheme for the $1/T^2$ scaling, using iterative estimation and feedback.
In each iteration (indexed by $k$), the prior width $\omega_{\rm DR,k}$ can be further reduced from $\omega_{\rm DR}$, leading to the BMSE $(\Delta\omega_k)^2\propto (\ln N/N^2)\omega_{\rm DR,k}^2\propto \ln N/(N^2t_k^2)$, where we choose $t_k\propto 1/\omega_{\rm DR,k}$ due to the optimal relaxation rate $\Gamma_{\rm opt} \sim \omega_{\rm DR,k}$.
We perform feedback to center the residual signal near zero, and then start the next iteration with a reduced prior width, $\omega_{\rm DR,k+1}\sim \Delta\omega_k$, leading to a longer probe time $t_{k+1}\propto (N/\sqrt{\ln N})t_k$. 
Since the total probe time $T$ is dominated by the last iteration, this argument suggests the overall scaling $(\Delta\omega)^2\propto \ln N/(N^2T^2)$.
We leave the detailed analysis to future work.

\begin{figure}[t]
    \centering
    \includegraphics[width=1.0\columnwidth]{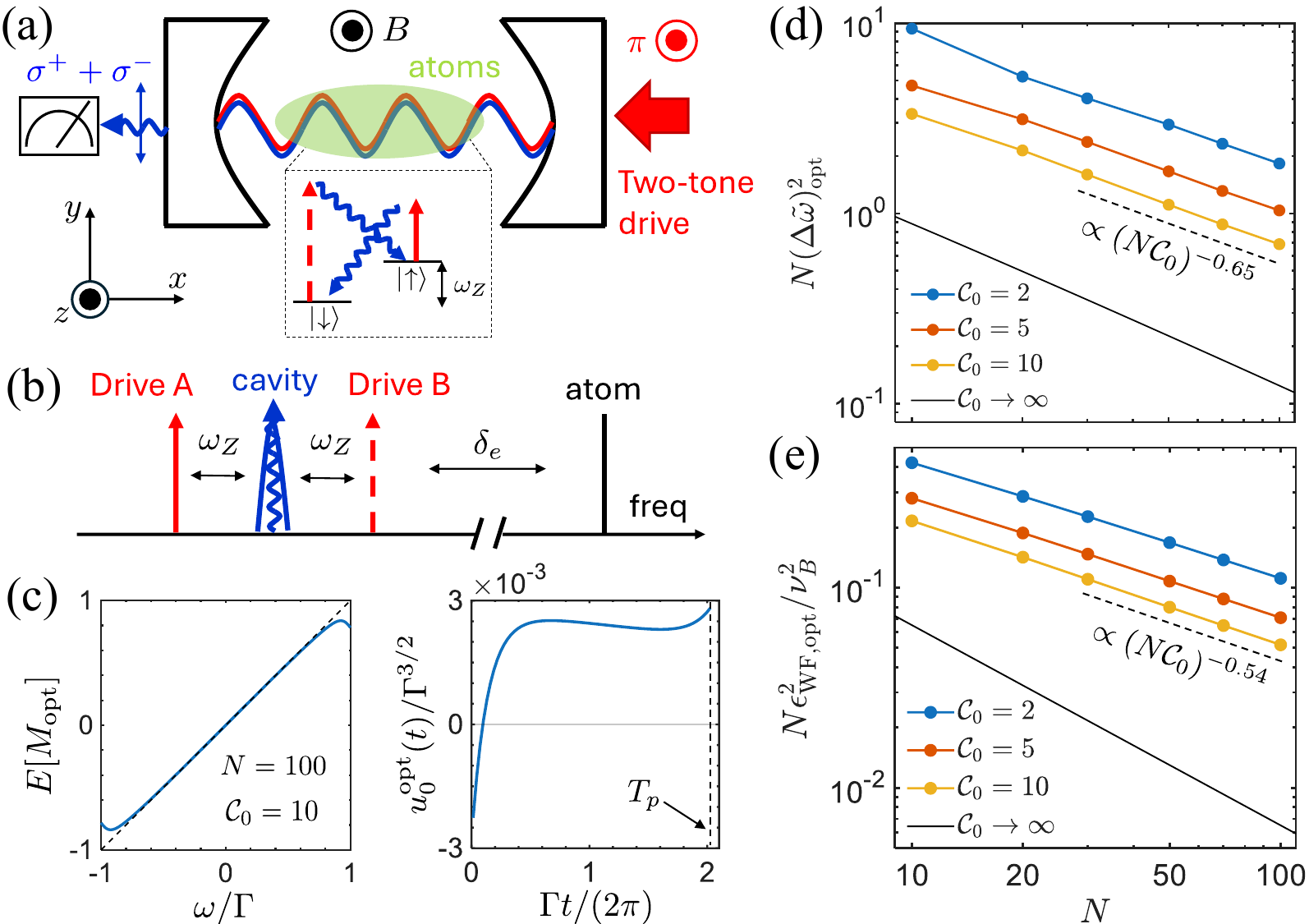}
    \caption{\textbf{Experimental implementations and effects of unwanted dissipation.} (a,b) An atomic ensemble with $F_g=F_e=1/2$ couples off-resonantly to an optical cavity with detuning $\delta_e$. Two vertically ($\pi$) polarized drives $A$ and $B$ (red solid and dashed arrows) are detuned from the cavity by $-\omega_Z$ and $+\omega_Z$, respectively. These drives induce a coherent superposition of collective $\hat{S}^{+}$ and $\hat{S}^{-}$ Raman processes that emit into the same horizontally $\sigma^++\sigma^-$ polarized cavity mode (blue color). We perform continuous homodyne detection of the emitted light. (c) We consider homodyne detection with reset period $T_p$ in the presence of unwanted dissipation. The left panel is the expectation value of the weighted integral of homodyne current, $E[M_{\rm opt}]$, using the matched filter optimized at $\nu=0$ and $\omega=0$. The right panel shows the optimal matched filter $u_{0}^{\rm opt}(t)$ used in the left panel for atom number $N=100$ and single-particle cooperativity $\mathcal{C}_0=10$. (d,e) Scaling of (d) optimal BMSE (dimensionless variance contribution ($\Delta\tilde{\omega}_{\rm opt})^2$) and (e) optimal waveform estimation error ($\epsilon^2_{\rm WF, opt}$) as a function of $N$ and  $\mathcal{C}_0$.}  
    \label{fig:exp}
\end{figure}

{\it Experimental implementations.}---Here we discuss the physical realization of our scheme. 
The schemes for dissipative spin squeezing discussed in prior works~\cite{DallaTorre2013,Groszkowski2022} can be directly adapted to our case by adding homodyne detection of the light emitted by the cavity.
As shown in Fig.~\ref{fig:exp}(a) and (b), we introduce a different choice of external drive and cavity polarizations, leading to simplified single-particle dissipation processes.

We consider an ensemble of atoms trapped inside an optical cavity, and off-resonantly couple the optical transition between hyperfine spin $F_g=1/2$ and $F_e=1/2$ (atomic linewidth $\gamma$) to the cavity resonance (cavity linewidth $\kappa$) with detuning $\delta_e$. 
We use $g$ to denote the atom-cavity coupling strength when the Clebsch-Gordan coefficient is set to $1$, and $\omega_Z$ to denote the frequency splitting between the two $F_g=1/2$ hyperfine spin states (labeled by $|\uparrow\rangle$ and $|\downarrow\rangle$ states). 
The quantization axis is perpendicular to the cavity axis, leading to vertical ($\pi$) and horizontal ($\sigma^{+}+\sigma^{-}$) polarizations supported by the cavity.
We then apply two-tone Rabi drives between the ground and excited manifolds along the cavity with vertical polarization: Drive $A$ has Rabi frequency $\Omega_A$ and cavity detuning $-\omega_Z$; drive $B$ has Rabi frequency $\Omega_B$ and cavity detuning $+\omega_Z$.
This leads to a linear combination of two collective emission processes resonant with the horizontal polarization of the cavity, which is the process required to engineer dissipative spin-squeezed states.

We assume that the atom-cavity detuning $\delta_e$ is the largest frequency scale, i.e. $|\delta_e|\;\gg \Omega_A, \Omega_B,\gamma,\omega_Z$, which allows us to adiabatically eliminate excited states.
This assumption also leads to spin-independent single-particle Rayleigh scattering processes and a vanishing differential AC Stark shift on the two spin states; thus, only single-particle Raman scattering processes are relevant for spin dynamics.
One can further adiabatically eliminate the cavity modes assuming $\kappa\gg |g\Omega_A\sqrt{N}/\delta_e|, |g\Omega_B\sqrt{N}/\delta_e|$, and ignore off-resonant collective emission processes assuming $\omega_Z\gg \kappa$.
Under these conditions, the system can be described by the following effective Lindblad master equation,
\begin{equation}
    \begin{aligned}
    \frac{d}{dt}\hat{\rho} &= \frac{\Gamma_{\rm eff}}{\cosh(2r)}\mathcal{D}\Big[\cosh(r)\hat{S}^{-}-\sinh(r)\hat{S}^{+}\Big]\hat{\rho}\\
    &+\frac{\gamma_{\rm eff}}{2}\sum_j \Big(\mathcal{D}[\hat{\sigma}_j^{+}] + \mathcal{D}[\hat{\sigma}_j^{-}]\Big)\hat{\rho} -i\Big[\omega(t)\hat{S}^x,\hat{\rho}\Big],
    \end{aligned}
    \label{eq:exp}
\end{equation}
where $\omega(t)$ is the external signal, and the dissipator strength for spin squeezing $\Gamma_{\rm eff}$ and single-particle Raman scattering $\gamma_{\rm eff}$ are given by
\begin{equation}
    \Gamma_{\rm eff} = \frac{g^2(|\Omega_A|^2+|\Omega_B|^2)}{9\delta_e^2\kappa}, \quad \gamma_{\rm eff} = \frac{\gamma(|\Omega_A|^2+|\Omega_B|^2)}{9\delta_e^2}.
\end{equation}
The squeezing strength $r$ is given by $\tanh(r) = |\Omega_B/\Omega_A|$, and we set $\mathrm{Arg}(\Omega_B/\Omega_A)=\pi$ to realize Eq.~(\ref{eq:exp}).
Notice that $\Gamma_{\rm eff}/\gamma_{\rm eff} = \mathcal{C}_0/4$, where $\mathcal{C}_0=4g^2/(\kappa\gamma)$ is the single-particle cooperativity.
$\Gamma_{\rm eff}$ is related to the relaxation rate $\Gamma$ in Eq.~(\ref{eq:dissipator}) by $\Gamma=N\Gamma_{\rm eff}/[2\cosh(2r)]$.

{\it Effects of unwanted dissipation.}---We perform the same homodyne measurement (see Eq.~(\ref{eq:current})) under the evolution of Eq.~(\ref{eq:exp}). 
In the presence of unwanted dissipation characterized by single-particle cooperativity $\mathcal{C}_0$, one cannot simply take the long-time limit since spin squeezing vanishes in the dissipative steady state.
Instead, we initialize all the spins pointing down, let the system evolve and perform homodyne measurement for time $T_{p}$, and reset the system back to the initial state (assuming zero reset time).
We then take the limit of a large number of repetitions. 
Note that the external signal $\omega(t)$ is not reset.
Numerical calculations below are based on exact Lindblad dynamics with permutational invariance \cite{Chase2008}.

First, we discuss the local signal-to-noise ratio (SNR) near $\omega(t)=0$. 
Since repetitions with period $T_p$ can couple frequency components $\nu\rightarrow \nu + 2\pi k/T_p$, with $k$ an integer, we assume the external signal only has frequency components within $|\nu|\,<\pi/T_p$, allowing each frequency component to be treated independently.
We consider the weighted integral of the homodyne current, $\hat{M}_{u,\nu} = \int_0^{T_{p}}u^{*}_{\nu}(t)\hat{I}(t)dt$, where $u_{\nu}(t)$ is the weighting function for estimating frequency component $\nu$.
In this case, the detector gain is given by $\chi_{IF}(t,t') = \mathrm{Tr}[i(\hat{L}-\hat{L}^{\dag})e^{\mathcal{L}_0(t-t')}\mathcal{L}_1e^{\mathcal{L}_0t'}\hat{\rho}(0)]$, where $\mathcal{L}_0$ is given by Eq.~(\ref{eq:exp}) with $\omega=0$, $\mathcal{L}_1\hat{\rho}=-i[\hat{S}^x,\hat{\rho}]$, and $\hat{\rho}(0)$ is the density matrix for the initial state with all spins pointing down.
So one can define the frequency-resolved response as $s_{\nu}(t) = \int_0^t \chi_{IF}(t,t')e^{i\nu t'}dt'$.
We choose the normalization of the weighting function $u_{\nu}(t)$ as $\int_0^{T_p}u^{*}_{\nu}(t)s_{\nu}(t)dt = 1$, which leads to unit response for the external signal.
The local SNR near $\omega(t)=0$ is thus given by
\begin{equation}
    \mathrm{SNR}_{u,\nu} = \frac{1}{\mathrm{Var}[M_{u,\nu}]_{\omega=0}},
\end{equation}
where $\mathrm{Var}[M_{u,\nu}]_{\omega}=\int_0^{T_{p}}\int_0^{T_{p}}u^{*}_{\nu}(t)C_{II}^{(\omega)}(t,t')u_{\nu}(t')dtdt'$, and $C_{II}^{(\omega)}(t,t') = \frac{1}{2}\langle\{\hat{I}(t),\hat{I}(t')\}\rangle - \langle\hat{I}(t)\rangle\langle\hat{I}(t')\rangle$ is the auto-correlation function for constant external signal $\omega(t)\rightarrow\omega$. 
Similar to Ref.~\onlinecite{Belliardo2026}, we optimize the weighting function $u_{\nu}(t)$ via matched filtering. 
The optimal weighting function and corresponding SNR are given by
\begin{equation}
    u^{\rm opt}_{\nu}(t) = \frac{h_{\nu}(t)}{\int_0^{T_p}h_{\nu}(t)s^{*}_{\nu}(t)dt}, \; \mathrm{SNR}^{\rm max}_{\nu} = \int_0^{T_p}h_{\nu}(t)s^{*}_{\nu}(t)dt,
    \label{eq:snrmax}
\end{equation}
where $h_{\nu}(t)$ is the solution of the integral equation $\int_0^{T_{p}}C_{II}^{(0)}(t,t')h_{\nu}(t')dt'=s_{\nu}(t)$. 

For large quasi-static signals, i.e., $\omega(t)$ nearly constant for a single shot, one can take the weighting function $u^{\rm opt}_{0}(t)$ optimized near $\omega=0$ (see the right panel of Fig.~\ref{fig:exp}(c)), and then apply it to all possible $\omega$ in the prior distribution.
Note that the $\mathrm{SNR}^{\rm max}_{0}(T_p)$ in Eq.~(\ref{eq:snrmax}) is the single-shot SNR.
To account for repetitions, for simplicity we choose $T_p$ by maximizing $\mathrm{SNR}^{\rm max}_{0}(T_p)/T_p$.
In the left panel of Fig.~\ref{fig:exp}(c), we show that $u^{\rm opt}_{0}(t)$ already ensures that $\mathrm{E}[M_{u,\nu=0}]_{\omega} = \int_0^{T_p}u_{0}(t)\mathrm{E}[I(t)]_{\omega}dt$ depends nearly linearly on $\omega$ over the whole prior range.
For simplicity, we can use the linear estimator $\omega_{\rm est}(M_{u,\nu=0})=M_{u,\nu=0}$. 
For comparison with Fig.~\ref{fig:bayesian}(c), we focus on the dimensionless variance contribution of the BMSE,
\begin{equation}
    (\Delta\tilde{\omega})^2 = \frac{2\pi T_p}{\omega_{\rm DR}}\int d\omega \mathcal{P}(\omega)\mathrm{Var}[M_{u,\nu=0}]_{\omega}.
\end{equation}
We optimize the dissipator strength $\Gamma_{\rm eff}$ and squeezing strength $r$ with fixed prior range $\omega_{\rm DR}$ and single-particle cooperativity $\mathcal{C}_0$.
Fig.~\ref{fig:exp}(d) indicates $N(\Delta\tilde{\omega})^2_{\rm opt}\propto (N\mathcal{C}_0)^{-0.65}$, using numerical results up to $N=100$.

The same matched-filter construction can be extended to a weak broadband field $\omega(t)$ with frequency components in the range $[-\nu_B,\nu_B]$. For simplicity, we restrict the single-shot duration $T_p < \pi/\nu_B$, allowing each frequency component to be reconstructed independently. This leads to the following estimator for each frequency component,
\begin{equation}
    \omega_{\rm est}(\nu) = \frac{T_p}{\sqrt{T}}\sum_{k}
    M_{u,\nu}(k)e^{-i\nu kT_p},
\end{equation}
where $k$ labels repetitions, and $T$ is the total probe time.
The imprecision noise is thus given by
\begin{equation}
    S_{\rm imp}(\nu)=\frac{T_p}{\mathrm{SNR}^{\rm max}_{\nu}(T_p)}.
\end{equation}
The waveform estimation error $\epsilon^2_{\rm WF}$ can be obtained using Eq.~(\ref{eq:waveformerr}).
We optimize the dissipator strength $\Gamma_{\rm eff}$, squeezing strength $r$ and single-shot duration $T_p$ with fixed bandwidth $\nu_B$ and single-particle cooperativity $\mathcal{C}_0$.
Fig.~\ref{fig:exp}(e) shows $N\epsilon^2_{\rm WF, opt}/\nu_B^2\propto (N\mathcal{C}_0)^{-0.54}$, using numerical results up to $N=100$.
Note that for all the points in Fig.~\ref{fig:exp}(e), the optimal $T_p$ is at the upper boundary $\pi/\nu_B$, indicating that further improvement of $\epsilon^2_{\rm WF}$ beyond the constraint $T_p < \pi/\nu_B$ might be possible.

\end{document}


\title{A simple route to Heisenberg-limited sensing beyond weak static signals: Supplemental Material}
\author{Anjun Chu}
\affiliation{Pritzker School of Molecular Engineering, University of Chicago, Chicago, Illinois 60637, USA}
\author{Martin Koppenh\"{o}fer}
\affiliation{Fraunhofer Institute for Applied Solid State Physics IAF, Tullastr.~72, 79108 Freiburg, Germany}
\author{Aashish A. Clerk}
\affiliation{Pritzker School of Molecular Engineering, University of Chicago, Chicago, Illinois 60637, USA}
\date{\today}
\maketitle

\section{Exact steady-state solution}

\subsection{Model}
Here we provide a detailed derivation of the exact steady-state solution of the following Lindblad master equation, 
\begin{equation}
    \frac{d}{dt}\hat{\rho} = \mathcal{L}\hat{\rho} = -i\Big[\omega\hat{S}^x,\hat{\rho}\Big]+\mathcal{D}[\hat{L}]\hat{\rho},
\end{equation}
where $\mathcal{D}[\hat{L}]\hat{\rho} = \hat{L}\hat{\rho}\hat{L}^{\dag}-\{\hat{L}^{\dag}\hat{L},\hat{\rho}\}/2$ is the Lindblad superoperator describing dissipative dynamics induced by the jump operator $\hat{L}$,
\begin{equation}
    \hat{L} = \sqrt{\frac{2\Gamma}{N}}\bigg(\cosh(r)\hat{S}^{-}-\sinh(r)\hat{S}^{+}\bigg).
\end{equation}
For the ideal collective dynamics, we work in the fully symmetric spin sector $S=N/2$.
One can derive the exact steady-state solution by rewriting the Lindblad master equation as follows,
\begin{equation}
    \frac{d}{dt}\hat{\rho} = \frac{2\Gamma}{N}\mathcal{D}[\hat{\Sigma}]\hat{\rho},
\end{equation}
where we absorb the Hamiltonian term into the jump operator,
\begin{equation}
    \hat{\Sigma}=\cosh(r)\hat{S}^{-}-\sinh(r)\hat{S}^{+}+i\eta\hat{\mathcal{I}}, \qquad \eta = \frac{N}{2}\frac{\omega}{\Gamma}e^{r}.
\end{equation}

\subsection{Pure steady-state solution}
A pure steady-state solution $|\psi_{\rm ss}\rangle$ satisfies
\begin{equation}
    \hat{\Sigma}|\psi_{\rm ss}\rangle = 0.
    \label{eq:Sigma}
\end{equation}
The jump operator $\hat{\Sigma}$ can be rewritten using the following similarity transformation \cite{Agarwal1990,Agarwal1989},
\begin{equation}
    \hat{\Sigma}=e^{\theta\hat{S}^z}\bigg(-i\zeta\hat{S}^y+i\eta \hat{I}\bigg)e^{-\theta\hat{S}^z}, \qquad e^{2\theta} = \tanh(r), \qquad \zeta=\sqrt{2\sinh(2r)},
    \label{eq:similarity}
\end{equation}
which relates the spectrum of $\hat{\Sigma}$ to that of the $\hat{S}^y$ spin component with discrete eigenvalues $m \in \{-N/2, -N/2+1, \dots, N/2\}$.
By picking the ratio $\eta/\zeta$ judiciously,
\begin{equation}
    \frac{\eta}{\zeta} = \frac{N\omega}{2\Gamma\sqrt{1-e^{-4r}}} = m,
    \label{eq:condition}
\end{equation}
the eigenvalues $m$ of $\hat{S}^y$ can be turned into zero eigenvalues of $\hat{\Sigma}$. 
The associated pure steady states take the following form,
\begin{equation}
    |\psi_{\rm ss}\rangle = \frac{1}{\sqrt{\mathcal{N}_m}} e^{\theta\hat{S}^z}|S^y=m\rangle,
\end{equation}
where $\mathcal{N}_m$ is the normalization constant given by
\begin{equation}
    \begin{aligned}
    \mathcal{N}_m = \langle S^y=m|e^{2\theta \hat{S}^z} | S^y=m\rangle = (\cosh\theta)^{2S} \ {}_2F_1\Big(-S-m,-S+m;1;\tanh^2\theta\Big). 
    \end{aligned} 
    \label{eq:norm}
\end{equation}
Here ${}_pF_q(a_1,\cdots,a_p;b_1,\cdots,b_q;z)$ is the hypergeometric function, and $S=N/2$. 
The hypergeometric function can be further simplified for large $N$ and $r$,
\begin{equation}
    \mathcal{N}_m 
    \approx I_0\Big(2\theta\sqrt{S^2-m^2}\Big) 
    \approx I_0\Big(2e^{-2r}\sqrt{S^2-m^2}\Big),
    \label{eq:nm}
\end{equation}
where $I_{\alpha}(z)$ is the modified Bessel function of the first kind. 
The first approximation takes the large-$N$ limit with fixed $S\theta$ and $m/S$.
The second approximation takes the limit $e^{2r}\gg 1$, leading to $\theta\approx -e^{-2r}$, so holding $S\theta$ fixed means holding $e^{2r}/N$ fixed, corresponding to the squeezing regime relevant for Heisenberg scaling. Ref.~\onlinecite{Barberena2024a} derives the same result for the case $m=0$ using a different approach. 

We now derive analytical expressions for the steady-state expectation values. Notice that
\begin{equation}
    \hat{\Sigma}=e^{-r}\hat{S}^x - ie^{r}\hat{S}^y + i\eta\hat{\mathcal{I}}.
    \label{eq:fac}
\end{equation}
Considering the real and imaginary parts of $\langle\psi_{\rm ss}|\hat{\Sigma}|\psi_{\rm ss}\rangle=0$ separately, we thus find
\begin{equation}
    \langle\hat{S}^x\rangle_{\rm ss}=0, \quad \langle\hat{S}^y\rangle_{\rm ss} = \frac{N}{2}\frac{\omega}{\Gamma}.
    \label{eq:sy}
\end{equation}
The expectation value for $\hat{S}^z$ can be evaluated using the exact form of $|\psi_{\rm ss}\rangle$,
\begin{equation}
    \langle\hat{S}^z\rangle_{\rm ss} = \frac{\langle S^y=m|e^{2\theta \hat{S}^z} \hat{S}^z| S^y=m\rangle}{\langle S^y=m|e^{2\theta \hat{S}^z} | S^y=m\rangle} = \frac{1}{2}\frac{d\ln \mathcal{N}_m}{d\theta}.
\end{equation}
Using Eq.~(\ref{eq:nm}), we get
\begin{equation}
    \langle\hat{S}^z\rangle_{\rm ss}\approx -e^{2r}\lambda\frac{I_1(2\lambda)}{I_0(2\lambda)}, \quad \lambda = e^{-2r}\sqrt{(N/2)^2-(\eta/\zeta)^2}.
    \label{eq:pure_sz}
\end{equation}
Similarly, $\langle\psi_{\rm ss}|\hat{\Sigma}^{\dag}\hat{\Sigma}|\psi_{\rm ss}\rangle=0$ leads to $e^{-2r}\mathrm{Var}(\hat{S}^x)_{\rm ss} + e^{2r}\mathrm{Var}(\hat{S}^y)_{\rm ss} + \langle\hat{S}^z\rangle_{\rm ss} = 0$, and the real part of $\langle\psi_{\rm ss}|\hat{\Sigma}^2|\psi_{\rm ss}\rangle=0$ leads to $e^{-2r}\mathrm{Var}(\hat{S}^x)_{\rm ss} = e^{2r}\mathrm{Var}(\hat{S}^y)_{\rm ss}$.
Therefore, we have
\begin{equation}
    \mathrm{Var}(\hat{S}^x)_{\rm ss} = -\frac{e^{2r}}{2}\langle\hat{S}^z\rangle_{\rm ss}, \quad \mathrm{Var}(\hat{S}^y)_{\rm ss} = -\frac{e^{-2r}}{2}\langle\hat{S}^z\rangle_{\rm ss}.
\end{equation}
The imaginary part of $\langle\psi_{\rm ss}|\hat{\Sigma}^2|\psi_{\rm ss}\rangle=0$ leads to
\begin{equation}
    \langle\{\hat{S}^x,\hat{S}^y\}\rangle_{\rm ss} = 0.
\end{equation}

\subsection{Mixed steady-state solution}
If $\eta/\zeta$ does not satisfy the condition described by Eq.~(\ref{eq:condition}), $\hat{\Sigma}$ is invertible since there are only nonzero eigenvalues. 
In this case, the steady-state solution is given by the following mixed state \cite{Agarwal1989,Agarwal1990},
\begin{equation}
    \hat{\rho}_{\rm ss} = \frac{1}{\mathcal{N}_{\omega}}(\hat{\Sigma}^{\dag}\hat{\Sigma})^{-1}.
    \label{eq:rho}
\end{equation}
Using Eq.~\eqref{eq:similarity} and working in the basis of eigenstates of $\hat{S}^y$, we can rewrite $\hat{\Sigma}^\dagger \hat{\Sigma} = \hat{A}^{-1} \hat{D} \hat{A} \hat{A} \hat{D} \hat{A}^{-1}$ with the diagonal matrix $\hat{D} = \sum_{m=-S}^S \vert S^y=m \rangle \zeta (m - \eta/\zeta) \langle S^y=m \vert$ and $\hat{A} = e^{\theta \hat{S}^z}$.
Its inverse is thus $(\hat{\Sigma}^\dagger \hat{\Sigma})^{-1} = \hat{A} \hat{D}^{-1} \hat{A}^{-1} \hat{A}^{-1} \hat{D}^{-1} \hat{A}$ and the normalization constant $\mathcal{N}_{\omega}$ is given by
\begin{equation}
    \mathcal{N}_{\omega} = \mathrm{Tr}\Big((\hat{\Sigma}^{\dag}\hat{\Sigma})^{-1}\Big) = \frac{1}{\zeta^2}\sum_{m,m'=-S}^S \frac{(-1)^{m-m'}|\langle S^y=m|e^{2\theta\hat{S}^z}|S^y=m'\rangle|^2}{(m-\eta/\zeta)(m'-\eta/\zeta)},
    \label{eq:rho:normalization}
\end{equation}
where we simplified the final expression using the relation $e^{-2\theta\hat{S}^z} = e^{i\pi\hat{S}^y}e^{2\theta\hat{S}^z}e^{-i\pi\hat{S}^y}$.

We are interested in first and second moments of $\hat{\rho}_\mathrm{ss}$ within the dynamic range of the sensor. 
Therefore, we focus on the case where $\eta/\zeta \in [-N/2,N/2]$ and $\eta/\zeta$ is not too close to the endpoints $\pm N/2$.
The summand in Eq.~\eqref{eq:rho:normalization} takes its largest value near $m-\eta/\zeta = O(1)$, $m'-\eta/\zeta = O(1)$, so we can apply the Bessel-function approximation for the numerator similar to Eq.~(\ref{eq:nm}), $|\langle S^y=m|e^{2\theta\hat{S}^z}|S^y=m'\rangle |^2\approx [I_{m-m'}(2\lambda)]^2$, 
reparametrize the summation using $m' = m + k$ with $k$ an integer,
and extend the summation over $m$ to all integers or half-integers in the large-$N$ limit, 
\begin{equation}
    \begin{aligned}
    \mathcal{N}_{\omega} \approx \frac{1}{\zeta^2}\sum_{k=-\infty}^\infty (-1)^{k}[I_{k}(2\lambda)]^2\sum_{m}\frac{1}{(m-\eta/\zeta)(m+k-\eta/\zeta)},
    \end{aligned}
\end{equation}
where $m$ runs over all integers (half-integers) for even (odd) $N$. 
If $k\neq 0$, we have
\begin{equation}
    \sum_{m}\frac{1}{(m-\eta/\zeta)(m+k-\eta/\zeta)} = \sum_m\frac{1}{k}\bigg(\frac{1}{m-\eta/\zeta}-\frac{1}{m+k-\eta/\zeta}\bigg) = 0.
\end{equation}
Therefore, only the $k=0$ term contributes, leading to
\begin{equation}
    \mathcal{N}_{\omega}\approx \begin{cases}
        \displaystyle\frac{(\pi/\zeta)^2}{\sin^2(\pi\eta/\zeta)}[I_{0}(2\lambda)]^2 \quad \mathrm{even}\; N,\\
        \displaystyle\frac{(\pi/\zeta)^2}{\cos^2(\pi\eta/\zeta)}[I_{0}(2\lambda)]^2 \quad \mathrm{odd}\; N.\\
    \end{cases}
\end{equation}
In the following, we focus on even $N$. The corresponding large-$N$ expressions for odd $N$ follow from the simultaneous substitutions $\sin(\pi \eta/\zeta)\to-\cos(\pi \eta/\zeta)$ and $\cos(\pi \eta/\zeta)\to\sin(\pi \eta/\zeta)$.
Ref.~\onlinecite{Barberena2024a} derives the same result using a different approach for the case of $\eta=0$ and odd $N$.

We can now derive analytical formulae for steady-state expectation values. We have
\begin{equation}
    \begin{aligned}
    \langle\hat{S}^z\rangle_{\rm ss} = \frac{1}{\mathcal{N}_{\omega}}\mathrm{Tr}\Big[\hat{S}^z(\hat{\Sigma}^{\dag}\hat{\Sigma})^{-1}\Big] = \frac{1}{4}\frac{d\ln\mathcal{N}_{\omega}}{d\theta}\approx -e^{2r}\lambda\frac{I_1(2\lambda)}{I_0(2\lambda)}.
    \end{aligned}
\end{equation}
Here, we consider $\lambda \approx -\theta\sqrt{(N/2)^2-(\eta/\zeta)^2}$, and we fix the values of $\zeta$ and $\eta$ for the derivative.
This result shows that, in the regime where the Bessel function approximation is valid, we have the same formula for $\langle\hat{S}^z\rangle_{\rm ss}$ both for a pure steady state (see Eq.~(\ref{eq:pure_sz})) and for a mixed steady state. 
Using Eqs.~(\ref{eq:similarity}) and (\ref{eq:fac}), we have 
\begin{equation}
    \begin{aligned}
    e^{-r}\langle\hat{S}^x\rangle_{\rm ss} - ie^{r}\langle\hat{S}^y\rangle_{\rm ss} + i\eta = \frac{1}{\mathcal{N}_{\omega}}\mathrm{Tr}\Big((\hat{\Sigma}^{\dag})^{-1}\Big) = -\frac{i}{\zeta\mathcal{N}_{\omega}}\mathrm{Tr}\Big((\hat{S}^y-\eta/\zeta)^{-1}\Big) = -\frac{i}{\zeta\mathcal{N}_{\omega}}h_S(\eta/\zeta),
    \end{aligned}
\end{equation}
which leads to
\begin{equation}
    \langle \hat{S}^x\rangle_{\rm ss} = 0, \qquad \langle \hat{S}^y\rangle_{\rm ss} = \frac{N}{2}\frac{\omega}{\Gamma} + \frac{e^{-r}}{\zeta\mathcal{N}_{\omega}}h_S(\eta/\zeta),
\end{equation}
where
\begin{equation}
    h_S(\eta/\zeta) = \sum_{m=-S}^{S}\frac{1}{m-\eta/\zeta} \approx  -\pi\cot(\pi \eta/\zeta) + \ln\bigg(\frac{S-\eta/\zeta}{S+\eta/\zeta}\bigg).
\end{equation}
Again, in the last step we considered the large-$S$ limit. So we have
\begin{equation}
    \begin{aligned}
    \langle \hat{S}^y\rangle_{\rm ss} \approx \frac{N}{2}\frac{\omega}{\Gamma}\bigg[1 - \frac{\sin(\pi\eta/\zeta)\cos(\pi\eta/\zeta)}{(\pi\eta/\zeta)[I_0(2\lambda)]^2} + \frac{1}{\pi}\frac{\sin^2(\pi\eta/\zeta)}{(\pi\eta/\zeta)[I_0(2\lambda)]^2}\ln\bigg(\frac{S-\eta/\zeta}{S+\eta/\zeta}\bigg)\bigg].
    \end{aligned}
    \label{eq:linerr}
\end{equation}
Compared to the linear relation $\langle\hat{S}^y\rangle_{\rm ss,lin}=N\omega/(2\Gamma)$ valid for a pure steady state (see Eq.~\eqref{eq:sy}), the relative error is bounded by
\begin{equation}
    \frac{|\langle \hat{S}^y\rangle_{\rm ss} - \langle \hat{S}^y\rangle_{\rm ss,lin}|}{|\langle \hat{S}^y\rangle_{\rm ss,lin}|}\lesssim \frac{1}{[I_0(2\lambda)]^2} \sim 4\pi\lambda e^{-4\lambda}.
\end{equation}
One can conclude that for $Ne^{-2r}\gtrsim 1$, away from the endpoints of the dynamic range, the deviation in $\langle \hat{S}^y\rangle_{\rm ss}$ from the linear relation is exponentially suppressed.

We now calculate steady-state variances. Considering
\begin{equation}
    \begin{aligned}
    e^{-2r}\langle\hat{S}^x\hat{S}^x\rangle_{\rm ss} + e^{2r}\langle(\hat{S}^y-\eta e^{-r})^2\rangle_{\rm ss} + \langle\hat{S}^z\rangle_{\rm ss} = \frac{1}{\mathcal{N}_{\omega}}\mathrm{Tr}\Big(\hat{\Sigma}^{\dag}\hat{\Sigma}(\hat{\Sigma}^{\dag}\hat{\Sigma})^{-1}\Big) = \frac{N+1}{\mathcal{N}_{\omega}},
    \end{aligned}
\end{equation}
\begin{equation}
    \begin{aligned}
    e^{-2r}\langle\hat{S}^x\hat{S}^x\rangle_{\rm ss} - e^{2r}\langle(\hat{S}^y-\eta e^{-r})^2\rangle_{\rm ss} -i \langle\{\hat{S}^x,\hat{S}^y\}\rangle_{\rm ss} &= \frac{1}{\mathcal{N}_{\omega}}\mathrm{Tr}\Big(\hat{\Sigma}(\hat{\Sigma}^{\dag})^{-1}\Big)\\
    &= -\frac{N+1}{\mathcal{N}_{\omega}}\bigg[1+\frac{2}{e^{4r}-1}\bigg(1+\frac{(\eta/\zeta)h_S(\eta/\zeta)}{N+1}\bigg) \bigg],
    \end{aligned}
\end{equation}
we find the results
\begin{equation}
    \langle\{\hat{S}^x,\hat{S}^y\}\rangle_{\rm ss} = 0,
\end{equation}
\begin{equation}
    \mathrm{Var}(\hat{S}^x)_{\rm ss} = -\frac{e^{2r}}{2}\langle\hat{S}^z\rangle_{\rm ss} - \frac{N+1}{\mathcal{N}_{\omega}}\frac{e^{2r}}{e^{4r}-1}\bigg(1+\frac{(\eta/\zeta)h_S(\eta/\zeta)}{N+1}\bigg),
\end{equation}
\begin{equation}
     \mathrm{Var}(\hat{S}^y)_{\rm ss} = -\frac{e^{-2r}}{2}\langle\hat{S}^z\rangle_{\rm ss} + \frac{N+1}{\mathcal{N}_{\omega}}e^{-2r}\bigg[1+\frac{1}{e^{4r}-1}\bigg(1+\frac{(\eta/\zeta)h_S(\eta/\zeta)}{N+1}\bigg)\bigg] - \Big(\frac{e^{-r}}{\zeta\mathcal{N}_{\omega}}h_S(\eta/\zeta)\Big)^2.
\end{equation}
In the regime $1\lesssim Ne^{-2r}\ll N$, we have
\begin{equation}
    \begin{aligned}
    \mathrm{Var}(\hat{S}^y)_{\rm ss}\approx -\frac{e^{-2r}}{2}\langle\hat{S}^z\rangle_{\rm ss} + \frac{N+1}{\mathcal{N}_{\omega}}e^{-2r},
    \end{aligned}
\end{equation}
where the last term shows the leading-order deviation from the variance of a pure steady state.

\section{Sensing a static signal with a wide prior distribution}

\subsection{Homodyne detection}
We read out the external signal $\omega$ via the photonic output field $\hat{b}_{\rm out}$, as determined by the standard input-output relation in quantum optics \cite{Clerk2010,Gardiner2010},
\begin{equation}
    \hat{b}_{\rm out}(t) = -i\hat{L}(t) + \hat{b}_{\rm in}(t).
\end{equation}
Both input and output fields satisfy $[\hat{b}_{\alpha}(t),\hat{b}^{\dag}_{\alpha}(t')]=\delta(t-t')$, with $\alpha=\rm out/in$. The input field is always in the vacuum state since there is no external drive of the cavity. One can perform homodyne detection \cite{Wiseman2010} to measure a specific quadrature of the output field. In our case, we define the homodyne current operator as
\begin{equation}
    \hat{I}(t) = -\Big(\hat{b}_{\rm out}(t) + \hat{b}_{\rm out}^{\dag}(t)\Big).
\end{equation}
We characterize the steady-state homodyne current by the mean value $\langle\hat{I}(t)\rangle_{\rm ss}$ and the autocorrelation function $C_{II}(\tau)$. The mean homodyne current is given by
\begin{equation}
    \langle\hat{I}(t)\rangle_{\rm ss} = 2e^r\sqrt{\frac{2\Gamma}{N}}\;\langle\hat{S}^y\rangle_{\rm ss},
    \label{eq:meancurrent}
\end{equation}
in which we use $\langle\hat{b}_{\rm in}(t)\rangle_\mathrm{ss}=\langle\hat{b}_{\rm in}^{\dag}(t)\rangle_\mathrm{ss}=0$ since the input field is in the vacuum state for all times. The autocorrelation function of the homodyne current is defined as
\begin{equation}
    C_{II}(\tau) = \frac{1}{2}\Big\langle\{\hat{I}(t+\tau),\hat{I}(t)\}\Big\rangle_{\rm ss} - \langle\hat{I}(t)\rangle_{\rm ss}^2.
\end{equation}
One can simplify $C_{II}(\tau)$ using the following causal relations ($\hat{O}$ can be any system operator),
\begin{equation}
    \begin{gathered}
    [\hat{b}_{\rm in}(t+\tau),\hat{O}(t)] = [\hat{b}^{\dag}_{\rm in}(t+\tau),\hat{O}(t)] = 0 \quad \mathrm{if}\; \tau>0,\\
    [\hat{O}(t+\tau),\hat{b}_{\rm out}(t)] = [\hat{O}(t+\tau),\hat{b}^{\dag}_{\rm out}(t)] = 0 \quad \mathrm{if}\; \tau>0.
    \end{gathered}
    \label{eq:causal}
\end{equation}
The first line is because a future input field cannot affect a past system operator, and the second line is because a future system operator cannot affect a past output field. Also notice that $C_{II}(\tau)$ is symmetric for $\tau>0$ and $\tau<0$, so we can simply focus on the case $\tau>0$,
\begin{equation}
    \begin{aligned}
    \frac{1}{2}\Big\langle\{\hat{I}(\tau),\hat{I}(0)\}\Big\rangle_{\rm ss} &= \delta(\tau) + \Big\langle\hat{b}_{\rm out}(\tau)\hat{b}_{\rm out}(0)\Big\rangle_{\rm ss} + \Big\langle\hat{b}_{\rm out}^{\dag}(\tau)\hat{b}_{\rm out}(0)\Big\rangle_{\rm ss} + \Big\langle\hat{b}_{\rm out}^{\dag}(0)\hat{b}_{\rm out}(\tau)\Big\rangle_{\rm ss} + \Big\langle\hat{b}_{\rm out}^{\dag}(\tau)\hat{b}_{\rm out}^{\dag}(0)\Big\rangle_{\rm ss}\\
    &=\delta(\tau) - \Big\langle \hat{L}(\tau)\hat{L}(0)\Big\rangle_{\rm ss} + \Big\langle \hat{L}^{\dag}(\tau)\hat{L}(0)\Big\rangle_{\rm ss} + \Big\langle \hat{L}^{\dag}(0)\hat{L}(\tau)\Big\rangle_{\rm ss} - \Big\langle\hat{L}^{\dag}(0)\hat{L}^{\dag}(\tau)\Big\rangle_{\rm ss}\\
    &= \delta(\tau) + \mathrm{Tr}\Big((-\hat{L}+\hat{L}^{\dag})e^{\mathcal{L}\tau}(\hat{L}\hat{\rho}_{\rm ss} - \hat{\rho}_{\rm ss}\hat{L}^{\dag})\Big),
    \end{aligned}
\end{equation}
where we used the commutation relations of input and output fields as well as the fact that the input is a vacuum state.
Since $C_{II}(\tau)$ is symmetric, we replace $\tau$ by $|\tau|$ in the second term and obtain the autocorrelation function
\begin{equation}
    C_{II}(\tau)
    =\delta(\tau) + \mathrm{Tr}\Big(i(\hat{L}-\hat{L}^{\dag})e^{\mathcal{L}|\tau|}\hat{K}_{I}\Big),
\end{equation}
where
\begin{equation}
    \hat{K}_{I}=i\hat{L}\hat{\rho}_{\rm ss} -i\hat{\rho}_{\rm ss}\hat{L}^{\dag} - \langle\hat{I}\rangle_{\rm ss}\hat{\rho}_{\rm ss}.
    \label{eq:ki}
\end{equation}
In $C_{II}(\tau)$, the first term $\delta(\tau)$ is the photon shot noise and the second term describes the contribution from the spin system.
In the case of pure steady states, using Eq.~(\ref{eq:sy}), Eq.~(\ref{eq:meancurrent}) and $\hat{\Sigma}|\psi_{\rm ss}\rangle=0$, one can obtain $\hat{K}_I=0$, so the autocorrelation is exactly at the shot noise level, $C_{II}(\tau)=\delta(\tau)$.

For a static signal $\omega$, we consider the integrated homodyne current $\hat{M} = \int_0^T \hat{I}(t) dt$ at long probe times (i.e., the probe time $T$ is much larger than the system-relaxation time scale). 
We use $M$ to denote the measurement outcome of the integrated homodyne current. 
The mean value and the variance of $M$ are given by
\begin{equation}
    \frac{\mathrm{E}[M]}{T} \rightarrow \langle\hat{I}\rangle_{\rm ss} = 2e^r \sqrt{\frac{2\Gamma}{N}}\langle\hat{S}^y\rangle_{\rm ss},
\end{equation}
\begin{equation}
    \frac{\mathrm{Var}[M]}{T} \rightarrow \int_{-\infty}^{\infty} C_{II}(\tau) d\tau = 1+2\int_0^{\infty}d\tau\mathrm{Tr}\Big(i(\hat{L}-\hat{L}^{\dag})e^{\mathcal{L}\tau}\hat{K}_{I}\Big).
    \label{eq:varm}
\end{equation}
For a pure steady state, we have $\mathrm{Var}[M]/T\rightarrow 1$ due to photon shot noise. For a general mixed state, the second term is nonzero and we can define the excess noise $\mathrm{Var}[M]_{\rm ex}$ as the increase of $\mathrm{Var}[M]$ beyond the shot-noise level.

\subsection{Evaluation of excess noise}
Here, we explain the evaluation of the excess noise for a general mixed state,
\begin{equation}
    \frac{\mathrm{Var}[M]_{\rm ex}}{T} \rightarrow 2\int_0^{\infty}d\tau\mathrm{Tr}\Big(i(\hat{L}-\hat{L}^{\dag})e^{\mathcal{L}\tau}\hat{K}_{I}\Big) = 4e^r\sqrt{\frac{2\Gamma}{N}}\int_0^{\infty}d\tau\mathrm{Tr}\Big((e^{\mathcal{L}^{\dag}\tau}\hat{S}^y)\hat{K}_I\Big).
\end{equation}
We define the $\hat{X}_I$ operator by
\begin{equation}
    \hat{X}_I = \int_0^{\infty} d\tau e^{\mathcal{L}^{\dag}\tau}\Big(\hat{S}^{y}-\langle\hat{S}^y\rangle_{\rm ss}\hat{\mathcal{I}}\Big).
    \label{eq:qi}
\end{equation}
It satisfies $\mathrm{Tr}(\hat{X}_I\hat{\rho}_{\rm ss})=0$, and
\begin{equation}
    \mathcal{L}^{\dag}\hat{X}_I = \int_0^{\infty} d\tau \frac{d}{d\tau}\bigg(e^{\mathcal{L}^{\dag}\tau}\Big(\hat{S}^{y}-\langle\hat{S}^y\rangle_{\rm ss}\hat{\mathcal{I}}\Big)\bigg) = -\Big(\hat{S}_{y}-\langle\hat{S}^y\rangle_{\rm ss}\hat{\mathcal{I}}\Big).
    \label{eq:poisson}
\end{equation}
In the calculation above, we use the steady-state limit, $\lim_{\tau\rightarrow\infty}e^{\mathcal{L}^{\dag}\tau}\hat{S}^y = \langle\hat{S}^y\rangle_{\rm ss}\hat{\mathcal{I}}$, since the left steady state of $\mathcal{L}$ is the identity matrix $\hat{\mathcal{I}}$.
In this way, we do not need to determine $\hat{X}_I$ by integration but can solve a linear system of equations for $\hat{X}_I$ instead. Given $\hat{X}_I$, we can calculate the excess noise using
\begin{equation}
    \frac{\mathrm{Var}[M]_{\rm ex}}{T} \rightarrow 4e^r\sqrt{\frac{2\Gamma}{N}}\mathrm{Tr}\Big(\hat{X}_I\hat{K}_I\Big).
    \label{eq:excess1}
\end{equation}
One can perform exact numerical calculations using Eqs.~(\ref{eq:poisson}) and (\ref{eq:excess1}). 

In the following, we analytically evaluate the excess noise in the large-$N$ limit. We represent the operator $\hat{X}_I$ using its Husimi distribution $Q_{\hat{X}_I}(\mathbf{n})$, which is the expectation value of $\hat{X}_I$ with respect to a spin-coherent state parameterized by $\mathbf{n}=(x,y,z)$, with $\langle\hat{\mathbf{S}}\rangle/S=(x,y,-z)$. Eq.~(\ref{eq:qi}) becomes
\begin{equation}
    Q_{\hat{X}_I}(\mathbf{n}) = \langle\mathbf{n}|\hat{X}_I|\mathbf{n}\rangle = \int_0^{\infty} d\tau \Big(\langle\mathbf{n}|\hat{S}^{y}(\tau)|\mathbf{n}\rangle-\langle\hat{S}^y\rangle_{\rm ss}\Big).
\end{equation}
We then approximate $\langle\mathbf{n}|\hat{S}^{y}(\tau)|\mathbf{n}\rangle$ using the semiclassical trajectory of $S^y$ starting from the spin-coherent state $|\mathbf{n}\rangle$. The semiclassical equations are given by
\begin{equation}
    \frac{d}{d\tau}x \approx -\Gamma xz, \quad \frac{d}{d\tau}y \approx -\Gamma(y-y_{\rm ss}) z, \quad \frac{d}{d\tau}z \approx \Gamma(1-z^2-y_{\rm ss}y).
\end{equation}
We use this semiclassical approximation in the regime $Ne^{-2r}\gtrsim 1$.
The stable steady state of these equations is given by $(0,y_{\rm ss},z_{\rm ss})$, with $y_{\rm ss}=\omega/\Gamma$, $z_{\rm ss} = \sqrt{1-y^2_{\rm ss}}$. Starting from the spin-coherent state parameterized by $\mathbf{n} = (x_0,y_0,z_0)$, the exact solution of the semiclassical equations is given by
\begin{equation}
    x(\tau) = \frac{x_0}{D(\tau)}, \quad y(\tau) = y_{\rm ss} + \frac{y_0-y_{\rm ss}}{D(\tau)}, \quad z(\tau) = \frac{z_0\cosh(\Gamma z_{\rm ss}\tau)+(1-y_{\rm ss}y_0)\sinh(\Gamma z_{\rm ss}\tau)/z_{\rm ss}}{D(\tau)},
\end{equation}
where
\begin{equation}
    D(\tau) = 1 + \frac{z_0}{z_{\rm ss}}\sinh(\Gamma z_{\rm ss}\tau) + \frac{1-y_{\rm ss}y_0}{z_{\rm ss}^2}\bigg(\cosh(\Gamma z_{\rm ss}\tau)-1\bigg).
\end{equation}
So we have
\begin{equation}
    \begin{aligned}
    Q_{\hat{X}_I}(\mathbf{n}) \approx S(y_0-y_{\rm ss})\int_0^{\infty}d\tau \frac{1}{D(\tau)} = \frac{2S(y_0-y_{\rm ss})}{\Gamma R_0}\mathrm{atan2}\bigg(R_0,z_{\rm ss}+z_0\bigg),
    \end{aligned}
\end{equation}
where $R_0 = \sqrt{x_0^2+(y_0-y_{\rm ss})^2}$, and $\mathrm{atan2}(b,a)$ is the argument of the complex number $a+ib$. 

We now calculate $\mathrm{Tr}(\hat{X}_I\hat{K}_I)$. If we represent $\hat{K}_I$ using its Glauber-P distribution,
\begin{equation}
    \hat{K}_I = \frac{2S+1}{4\pi}\int d\mathbf{n} P_{\hat{K}_I}(\mathbf{n}) |\mathbf{n}\rangle\langle\mathbf{n}|,
\end{equation}
then we have
\begin{equation}
    \mathrm{Tr}(\hat{X}_I\hat{K}_I) = \frac{2S+1}{4\pi}\int d\mathbf{n} Q_{\hat{X}_I}(\mathbf{n})P_{\hat{K}_I}(\mathbf{n}).
\end{equation}
Using the fact that $\mathrm{Tr}(\hat{X}_I\hat{\rho}_{\rm ss})=0$, any term proportional to $\hat{\rho}_{\rm ss}$ in $\hat{K}_{I}$ does not change the trace $\mathrm{Tr}(\hat{X}_I\hat{K}_I)$. Instead of Eq.~(\ref{eq:ki}), we use 
\begin{equation}
    \hat{K}_I = \sqrt{\frac{2\Gamma}{N}}\bigg(i\hat{\Sigma}\hat{\rho}_{\rm ss} -i\hat{\rho}_{\rm ss}\hat{\Sigma}^{\dag}\bigg) = \frac{1}{\mathcal{N}_{\omega}}\sqrt{\frac{2\Gamma}{N}} \bigg(i(\hat{\Sigma}^{\dag})^{-1}-i\hat{\Sigma}^{-1}\bigg).
    \label{eq:kii}
\end{equation}
The trace $\mathrm{Tr}(\hat{X}_I\hat{K}_I)$ remains unchanged because the change in $\hat{K}_I$ is proportional to $\hat{\rho}_{\rm ss}$. 
Using 
\begin{equation}
    P_{\hat{S}^x}(\mathbf{n}) = (S+1)x_0, \quad P_{\hat{S}^y}(\mathbf{n}) = (S+1)y_0, \quad P_{\hat{S}^z}(\mathbf{n}) = -(S+1)z_0, \quad P_{\hat{I}} = 1,
\end{equation}
with $\mathbf{n} = (x_0,y_0,z_0)$, we have
\begin{equation}
    P_{\hat{\Sigma}}(\mathbf{n}) = e^{-r}(S+1)x_0 - ie^{r}(S+1)y_0 + i\eta, \quad P_{\hat{\Sigma}^{\dag}}(\mathbf{n}) = e^{-r}(S+1)x_0 + ie^{r}(S+1)y_0 - i\eta.
\end{equation}
Note that we are using the diagonal spin-coherent-state Glauber-P representation, which motivates $P_{\hat{\Sigma}^{-1}}(\mathbf{n})\approx 1/P_{\hat{\Sigma}}(\mathbf{n})$ as a reasonable approximation in the large-$N$ limit.
This is not an exact relation since the spin-coherent-state basis is overcomplete.
Substituting it into Eq.~(\ref{eq:kii}), we have
\begin{equation}
    \begin{aligned}
    P_{\hat{K}_I}(\mathbf{n}) \approx\frac{1}{S\mathcal{N}_{\omega}}\sqrt{\frac{2\Gamma}{N}}\frac{2e^r(y_0-y_{\rm ss})}{e^{-2r}x_0^2 + e^{2r}(y_0-y_{\rm ss})^2}.
    \end{aligned}
\end{equation}
Considering the regime $1\lesssim Ne^{-2r}\ll N$, we have
\begin{equation}
    \begin{aligned}
    \frac{\mathrm{Var}[M]_{\rm ex}}{T} \approx \frac{8}{\pi}\frac{1}{\mathcal{N}_{\omega}}\int d\mathbf{n}\;\frac{1}{R_0}\mathrm{atan2}\bigg(R_0,z_{\rm ss}+z_0\bigg).
    \end{aligned}
\end{equation}
Using the fact that
\begin{equation}
    \int d\mathbf{n}\;\frac{1}{R_0}\mathrm{atan2}\bigg(R_0,z_{\rm ss}+z_0\bigg) = \frac{\pi^3}{2}\bigg[1 + \frac{4}{\pi^2}\bigg(\mathrm{Li}_2\bigg(\frac{1-z_{\rm ss}}{1+z_{\rm ss}}\bigg)-\mathrm{Li}_2\bigg(-\frac{1-z_{\rm ss}}{1+z_{\rm ss}}\bigg)\bigg)\bigg],
\end{equation}
where $\mathrm{Li}_2(z)$ is the dilogarithm function, $\mathrm{Li}_2(z) = \sum_{k=1}^{\infty}z^k/k^2$.
Taking the leading-order term of this expansion, we have
\begin{equation}
    \begin{aligned}
    \frac{\mathrm{Var}[M]_{\rm ex}}{T}&\approx \frac{4\pi^2}{\mathcal{N}_{\omega}}\bigg(1+\frac{8}{\pi^2}\frac{1-z_{\rm ss}}{1+z_{\rm ss}}\bigg)\approx \frac{4\zeta^2\sin^2(\pi\eta/\zeta)}{[I_0(2\lambda)]^2}\bigg(1+\frac{8}{\pi^2}\frac{1-\sqrt{1-(2\eta/N\zeta)^2}}{1+\sqrt{1-(2\eta/N\zeta)^2}}\bigg).
    \end{aligned}
    \label{eq:excess}
\end{equation}
We benchmark this analytical result with exact numerical calculations in Fig.~\ref{fig:supp1}(a).
Note that this result is for even $N$, and for odd $N$ we need to replace the sine function by the cosine function. 

\subsection{Bayesian mean-squared error for a quasi-static signal}
Here we focus on the Bayesian framework for the estimation of a single parameter $\omega$ using the integrated homodyne current. 
We consider the external signal $\omega(t)$ as quasi-static, i.e., $\omega(t)$ is a fixed value within an experimental run but has shot-to-shot fluctuations described by the probability distribution $\mathcal{P}(\omega)$. 
Note that $\mathcal{P}(\omega)$ is also known as the prior information in Bayesian statistics.
We assume $\mathcal{P}(\omega)$ to be a uniform distribution between $-\omega_{\rm DR}/2$ and $\omega_{\rm DR}/2$, 
\begin{equation}
    \mathcal{P}(\omega) = \begin{cases}
    1/\omega_{\rm DR}, \quad |\omega| \leq \omega_{\rm DR}/2,\\
    0, \quad\;\;\;\quad |\omega| > \omega_{\rm DR}/2.
    \end{cases}
\end{equation}

We define the conditional probability for obtaining the integrated homodyne current record $M$ as $p(M|\omega)$, and then construct an estimator function $\omega_{\rm est}(M)$ to infer the actual parameter $\omega$. 
Motivated by the exact linear relation for pure steady states in Eq.~(\ref{eq:sy}), we use the following linear estimator,
\begin{equation}
    \omega_{\rm est}(M) = bM, \quad b = \frac{e^{-r}}{T}\sqrt{\frac{\Gamma}{2N}}.
\end{equation}
The measurement precision is characterized by the mean squared error (MSE) between the inferred parameter $\omega_{\rm est}(M)$ and the actual parameter $\omega$,
\begin{equation}
    \epsilon(\omega) = \int dM \Big(\omega-\omega_{\rm est}(M)\Big)^2  p(M|\omega).
    \label{eq:mse}
\end{equation}
The Bayesian mean squared error (BMSE) is given by averaging the MSE over the prior distribution, 
\begin{equation}
    (\Delta\omega)^2 = \int d\omega \epsilon(\omega) \mathcal{P}(\omega).
    \label{eq:bmse}
\end{equation}

Plugging the linear estimator into Eqs.~(\ref{eq:mse}-\ref{eq:bmse}), one obtains
\begin{equation}
    \begin{aligned}
    (\Delta\omega)^2 &= \int d\omega \mathcal{P}(\omega)\bigg(b^2\mathrm{Var}[M]_{\omega} + \Big(\omega-bE[M]_{\omega}\Big)^2\bigg)\\
    &= (\Delta\tilde{\omega})^2\frac{\omega_{\rm DR}}{2\pi T} + (\Delta\tilde{\omega})^2_{\rm bias} \bigg(\frac{\omega_{\rm DR}}{2\pi}\bigg)^2.
    \end{aligned}
    \label{eq:bmsev}
\end{equation}

The first term in Eq.~(\ref{eq:bmsev}) captures the contribution from the variance of the integrated homodyne current to the BMSE, 
\begin{equation}
    (\Delta\tilde{\omega})^2 = e^{-2r}\frac{\pi}{N}\frac{\Gamma}{\omega_{\rm DR}}\bigg(1+\frac{1}{\omega_{\rm DR}}\int_{-\omega_{\rm DR}/2}^{\omega_{\rm DR}/2}d\omega\frac{\mathrm{Var}[M]_{\rm ex}}{T}\bigg).
\end{equation}
One can evaluate this expression using Eq.~\eqref{eq:excess} with $2\eta/N\zeta\approx \omega/\Gamma$ and $2\lambda \approx Ne^{-2r}\sqrt{1-(\omega/\Gamma)^2}$. 
The $\sin^2$ or $\cos^2$ factor averages to $1/2$ due to the integration, such that we obtain
\begin{equation}
    \begin{aligned}
    \frac{1}{\omega_{\rm DR}}\int_{-\omega_{\rm DR}/2}^{\omega_{\rm DR}/2}d\omega\frac{\mathrm{Var}[M]_{\rm ex}}{T} &\approx \frac{4\pi N}{\omega_{\rm DR}}\int_{-\omega_{\rm DR}/2}^{\omega_{\rm DR}/2}d\omega \sqrt{1-(\omega/\Gamma)^2}\;e^{-2Ne^{-2r}\sqrt{1-(\omega/\Gamma)^2}}\bigg(1+\frac{8}{\pi^2}\frac{1-\sqrt{1-(\omega/\Gamma)^2}}{1+\sqrt{1-(\omega/\Gamma)^2}}\bigg)\\
    &\approx 8\pi \,e^{2r}\bigg(1+\frac{8}{\pi^2}\frac{1-\sqrt{1-(\omega_{\rm DR}/2\Gamma)^2}}{1+\sqrt{1-(\omega_{\rm DR}/2\Gamma)^2}}\bigg)\frac{\Gamma^2}{\omega_{\rm DR}^2}\bigg(1-\frac{\omega_{\rm DR}^2}{4\Gamma^2}\bigg)\exp\bigg(-2Ne^{-2r}\sqrt{1-\frac{\omega_{\rm DR}^2}{4\Gamma^2}}\bigg).
    \end{aligned}
    \label{eq:inte}
\end{equation}
In the last step, we considered $Ne^{-2r}\gg 1$ such that the integrand is dominated by the two endpoints.

\begin{figure}[t]
    \centering
    \includegraphics[width=0.6\textwidth]{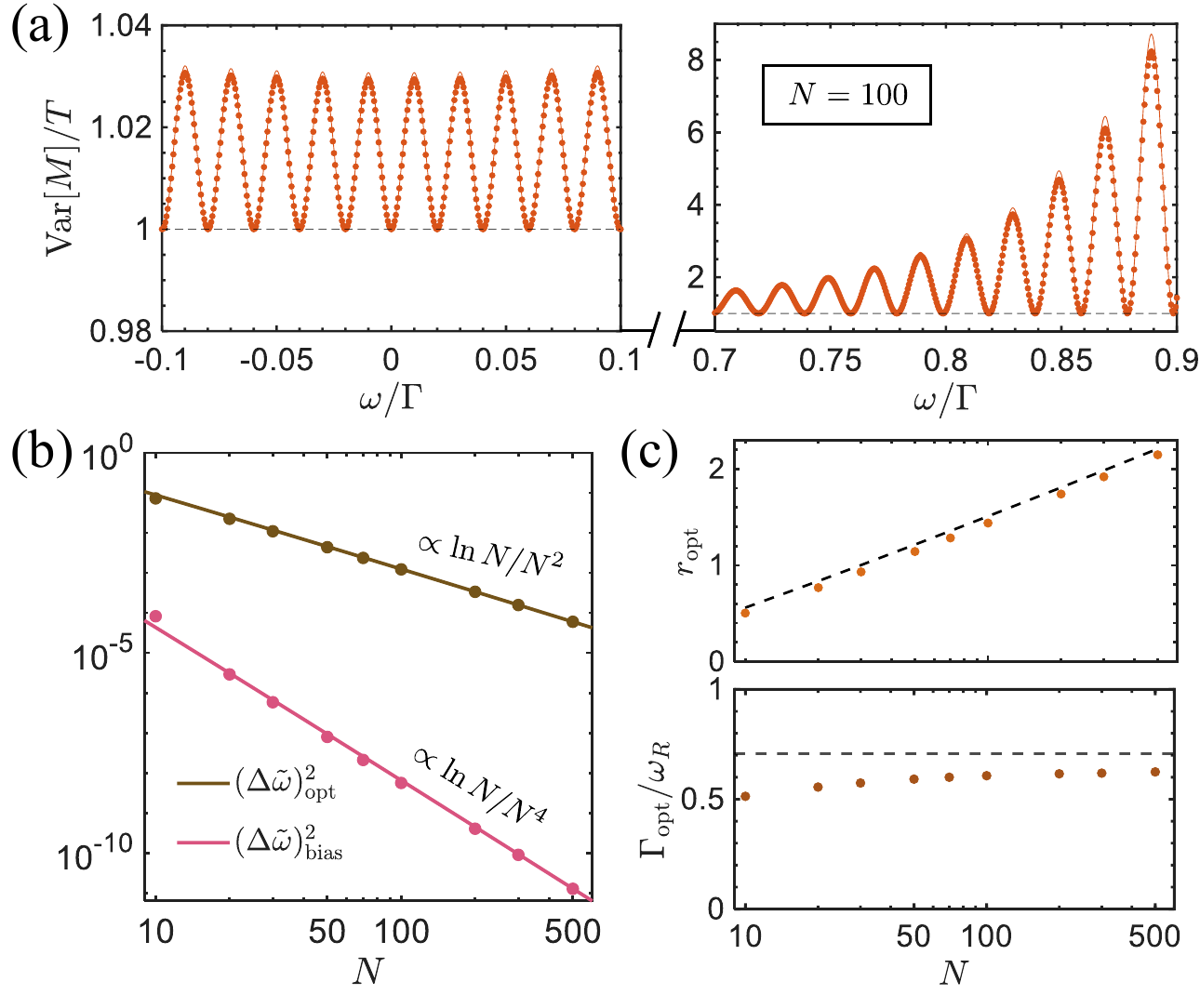}
    \caption{Comparison of analytical results (lines) with exact numerical calculations (points) for sensing a quasi-static signal with a wide prior distribution. (a) Variance of the integrated homodyne current at $r=r_{\rm opt}=1.4386$ with $N=100$. Analytical results are in Eqs.~(\ref{eq:varm}) and (\ref{eq:excess}). (b) Optimal $(\Delta\tilde{\omega})^2$ and the corresponding bias $(\Delta\tilde{\omega})^2_{\rm bias}$ as a function of atom number $N$. Analytical results are in Eqs.~(\ref{eq:optimalr}) and (\ref{eq:bias}). (c) Optimal choice of system parameters $r_{\rm opt}$ (upper panel) and $\Gamma_{\rm opt}$ (bottom panel) as a function of atom number $N$. Analytical results are in Eq.~(\ref{eq:optv}).}
    \label{fig:supp1}
\end{figure}

In the following, we calculate the minimum value of $(\Delta\tilde{\omega})^2$ for our chosen linear estimator, via optimization of the squeezing parameter $r$ and the relaxation rate $\Gamma$ given the fixed prior range $\omega_{\rm DR}$. Using the abbreviations $x=e^{-2r}$ and $s=\sqrt{1-(\omega_{\rm DR}/2\Gamma)^2}$, $A(s)=1+8(1-s)/[\pi^2(1+s)]$, we have
\begin{equation}
    (\Delta\tilde{\omega})^2 \approx \frac{\pi}{2N}\frac{1}{\sqrt{1-s^2}}\bigg(x+\frac{2\pi A(s)s^2}{1-s^2}e^{-2Nsx}\bigg).
\end{equation}
First, we optimize for $x$. Considering
\begin{equation}
    \frac{\partial (\Delta\tilde{\omega})^2}{\partial x} \approx \frac{\pi}{2N}\frac{1}{\sqrt{1-s^2}}\bigg(1 - \frac{4\pi N A(s)s^3}{1-s^2}e^{-2Nsx}\bigg) = 0, 
\end{equation}
we obtain
\begin{equation}
    e^{-2r_{\rm opt}} \approx \frac{1}{2Ns}\ln\bigg(\frac{4\pi N A(s)s^3}{1-s^2}\bigg), \quad \inf_{r}\;(\Delta\tilde{\omega})^2 \approx \frac{\pi}{4N^2}\frac{1}{s\sqrt{1-s^2}}\bigg[1 +\ln(4\pi N) + \ln\bigg(\frac{A(s)s^3}{1-s^2}\bigg)\bigg].
\end{equation}
Since the $s$-dependence inside the logarithm produces subleading corrections, we optimize $s$ only for the denominator of $\inf_{r}\;(\Delta\tilde{\omega})^2$, which yields $s_{\rm opt}\approx 1/\sqrt{2}$. Therefore, we have
\begin{equation}
    \Gamma_{\rm opt} \approx \frac{\omega_{\rm DR}}{\sqrt{2}}, \quad e^{-2r_{\rm opt}} \approx \frac{\sqrt{2}}{2N}\bigg(\ln(4\pi N) + \ln\bigg(\frac{1+8(\sqrt{2}-1)^2/\pi^2}{\sqrt{2}}\bigg)\bigg),
    \label{eq:optv}
\end{equation}
leading to
\begin{equation}
    \begin{aligned}
    (\Delta\tilde{\omega})^2_{\rm opt} = \inf_{r,\Gamma}\;(\Delta\tilde{\omega})^2 \approx \frac{\pi}{2N^2}\bigg[1 +\ln(4\pi N) + \ln\bigg(\frac{1+8(\sqrt{2}-1)^2/\pi^2}{\sqrt{2}}\bigg)\bigg] \approx \frac{\pi}{2N^2}\Big(\ln N +3.3\Big).
    \end{aligned}
    \label{eq:optimalr}
\end{equation}

The second term in Eq.~(\ref{eq:bmsev}) captures the bias of the linear estimator,
\begin{equation}
    \begin{aligned}
    (\Delta\tilde{\omega})^2_{\rm bias} &= \bigg(\frac{2\pi}{\omega_{\rm DR}}\bigg)^2\frac{1}{\omega_{\rm DR}}\int_{-\omega_{\rm DR}/2}^{\omega_{\rm DR}/2}d\omega\frac{|\langle \hat{S}^y\rangle_{\rm ss} - \langle \hat{S}^y\rangle_{\rm ss,lin}|^2}{\langle \hat{S}^y\rangle_{\rm ss,lin}^2}\omega^2.
    \end{aligned}
\end{equation}
Based on Eq.~(\ref{eq:linerr}), one can obtain $(\Delta\tilde{\omega})^2_{\rm bias}\propto (x/N)e^{-4Nsx}$. 
Substituting the optimal parameters for $(\Delta\tilde{\omega})^2_{\rm opt}$, we have $(\Delta\tilde{\omega})^2_{\rm bias}\propto \ln N/N^4$.
One can also estimate the prefactor using an analysis similar to Eq.~(\ref{eq:inte}), leading to
\begin{equation}
    (\Delta\tilde{\omega})^2_{\rm bias}\approx 0.0937\frac{\ln N + 2.3}{N^4}.
    \label{eq:bias}
\end{equation}
This result indicates that the bias term is negligible compared with the variance contribution if $\omega_{\rm DR}T\ll N^2$. Note that, for a given probe time $T$, this condition is satisfied for large enough $N$.
We benchmark all these analytical results with exact numerical calculations in Fig.~\ref{fig:supp1}(b) and (c).

\section{Sensing a weak signal with a broadband spectrum}

\subsection{Definition of key concepts}
We consider a general sensor that evolves under the Liouvillian $\mathcal{L}_0\hat{\rho} = -i [\hat{H}_0, \hat{\rho}] + \sum_k \mathcal{D}[\hat{L}_k] \hat{\rho}$ in the absence of an external signal.
We assume that there is a unique steady state $\hat{\rho}_{\rm ss}$ satisfying $\mathcal{L}_0\hat{\rho}_{\rm ss} = 0$.
We add a weak time-dependent signal $\omega(t)$ that couples to the detector's input operator $\hat{F}$,
\begin{equation}
    \hat{H}(t) = \hat{H}_0 + \omega(t)\,\hat{F},
\end{equation}
and we measure the detector's output operator $\hat{I}$. Based on linear response theory, one can obtain the detector gain using the generalized Kubo formula \cite{Clerk2010},
\begin{equation}
    \chi_{IF}(\tau) = -i\,\theta(\tau)\,\Big\langle \big[\hat{I}(\tau),\,\hat{F}(0)\big]\Big\rangle_{\rm ss}.
    \label{eq:gain}
\end{equation}
Here $\theta(\tau)$ is the Heaviside step function enforcing causality. Similarly, one can also define the reverse gain as
\begin{equation}
    \chi_{FI}(\tau) = -i\,\theta(\tau)\,\Big\langle \big[\hat{F}(\tau),\,\hat{I}(0)\big]\Big\rangle_{\rm ss}.
\end{equation}
One can also characterize the system using the autocorrelation function for the detector's output operator $\hat{I}$ (which corresponds to intrinsic output noise),
\begin{equation}
    C_{II}(\tau) = \frac{1}{2}\Big\langle\{\hat{I}(t+\tau),\hat{I}(t)\}\Big\rangle_{\rm ss} - \langle\hat{I}(t)\rangle_{\rm ss}^2,
\end{equation}
the autocorrelation function for the detector's input operator $\hat{F}$ (which corresponds to back-action noise),
\begin{equation}
    C_{FF}(\tau) = \frac{1}{2}\Big\langle\{\hat{F}(t+\tau),\hat{F}(t)\}\Big\rangle_{\rm ss} - \langle\hat{F}(t)\rangle_{\rm ss}^2,
\end{equation}
and the cross-correlation function,
\begin{equation}
    C_{IF}(\tau) = \frac{1}{2}\Big\langle\{\hat{I}(t+\tau),\hat{F}(t)\}\Big\rangle_{\rm ss} - \langle\hat{I}(t)\rangle_{\rm ss}\langle\hat{F}(t)\rangle_{\rm ss}.
\end{equation}
In the following, we define the corresponding spectral densities via Fourier transform,
\begin{equation}
    \chi_{IF}(\nu) = \int_{-\infty}^{\infty} d\tau e^{-i\nu\tau} \chi_{IF}(\tau), \quad \chi_{FI}(\nu) = \int_{-\infty}^{\infty} d\tau e^{-i\nu\tau} \chi_{FI}(\tau),
\end{equation}
\begin{equation}
    S_{II}(\nu) = \int_{-\infty}^{\infty} d\tau e^{-i\nu\tau} C_{II}(\tau), \quad S_{FF}(\nu) = \int_{-\infty}^{\infty} d\tau e^{-i\nu\tau} C_{FF}(\tau), \quad S_{IF}(\nu) = \int_{-\infty}^{\infty} d\tau e^{-i\nu\tau} C_{IF}(\tau).
\end{equation}

As discussed in Ref.~\cite{Clerk2010}, the spectral uncertainty principle is given by
\begin{equation}
    S_{II}(\nu)S_{FF}(\nu) \geq \frac{1}{2}\bigg[|S_{IF}(\nu)|^2+\frac{1}{4}\bigg|\chi_{IF}(\nu) - \chi_{FI}^{*}(\nu)\bigg|^2+\bigg|\Big(S_{IF}(\nu)\Big)^2+\frac{1}{4}\Big(\chi_{IF}(\nu) - \chi_{FI}^{*}(\nu)\Big)^2\bigg|\bigg].
\end{equation}
We consider vanishing reverse gain, i.e., $\chi_{FI}(\nu) = 0$, to avoid additional backaction from the output readout~\cite{Clerk2010}. Based on the triangle inequality of complex numbers, we have
\begin{equation}
\left|\Big(S_{IF}(\nu)\Big)^{2}+\frac{1}{4}\Big(\chi_{IF}(\nu)\Big)^{2}\right|
\geq \frac{1}{4}|\chi_{IF}(\nu)|^2-|S_{IF}(\nu)|^2,
\end{equation}
so the spectral uncertainty principle reduces to
\begin{equation}
    S_{II}(\nu)S_{FF}(\nu) \geq \frac{1}{4}|\chi_{IF}(\nu)|^2.
\end{equation}
One can also define the imprecision noise (which determines the uncertainty in the quantity to be measured due to the detector's intrinsic output noise) as
\begin{equation}
    S_{\rm imp}(\nu) = \frac{S_{II}(\nu)}{|\chi_{IF}(\nu)|^2},
\end{equation}
and the spectral uncertainty principle becomes
\begin{equation}
    S_{\rm imp}(\nu)S_{FF}(\nu) \geq \frac{1}{4}.
    \label{eq:sup}
\end{equation}

We now apply the general theory above to our model with unperturbed Liouvillian
\begin{equation}
    \mathcal{L}_0\hat{\rho} = -i\Big[\omega_{\rm fixed}\hat{S}^x,\hat{\rho}\Big] + \mathcal{D}[\hat{L}]\hat{\rho},
\end{equation}
where $\omega_{\rm fixed}$ is a fixed constant field. 
We set the detector output operator to $\hat{I}=-(\hat{b}_{\rm out}+\hat{b}_{\rm out}^{\dag})$.
We add a weak time-dependent signal $\omega(t)$ that couples to the detector input $\hat{F}=\hat{S}^x$ to perturb the system.
Using the causal relation in Eq.~(\ref{eq:causal}), one can obtain $\chi_{FI}(\nu) = 0$,
\begin{equation}
    \chi_{IF}(\nu) = \int_0^{\infty}d\tau e^{-i\nu \tau}\mathrm{Tr}\Big(i(\hat{L}-\hat{L}^{\dag})e^{\mathcal{L}_0\tau}\hat{K}_{\chi}\Big), \quad \hat{K}_{\chi} = -i[\hat{S}^x,\hat{\rho}_{\rm ss}],
\end{equation}
\begin{equation}
    S_{II}(\nu) = 1+2\,\mathrm{Re}\int_0^{\infty}d\tau e^{-i\nu \tau}\mathrm{Tr}\Big(i(\hat{L}-\hat{L}^{\dag})e^{\mathcal{L}_0\tau}\hat{K}_{I}\Big), \quad \hat{K}_{I}=i\hat{L}\hat{\rho}_{\rm ss} -i\hat{\rho}_{\rm ss}\hat{L}^{\dag} - \langle\hat{I}\rangle_{\rm ss}\hat{\rho}_{\rm ss},
\end{equation}
\begin{equation}
    S_{FF}(\nu) = 2\,\mathrm{Re}\int_0^{\infty}d\tau e^{-i\nu \tau}\mathrm{Tr}\Big(\hat{S}^xe^{\mathcal{L}_0\tau}\hat{K}_{F}\Big), \quad \hat{K}_{F}=\frac{1}{2}(\hat{S}^x\hat{\rho}_{\rm ss} + \hat{\rho}_{\rm ss}\hat{S}^x) - \langle\hat{S}^x\rangle_{\rm ss}\hat{\rho}_{\rm ss}.
\end{equation}

Note that $\langle\hat{S}^x\rangle_{\rm ss}=0$ for all values of $\omega_{\rm fixed}$. For $S_{IF}(\nu)$, we need to treat the cases $\tau>0$ and $\tau<0$ separately.
For $\tau>0$ we have
\begin{equation}
    \frac{1}{2}\Big\langle\{\hat{I}(\tau),\hat{F}(0)\}\Big\rangle_{\rm ss} = \frac{1}{2}\Big\langle\{i\hat{L}(\tau)-i\hat{L}^{\dag}(\tau),\hat{S}^x(0)\}\Big\rangle_{\rm ss} = \frac{1}{2}\mathrm{Tr}\Big(i(\hat{L}-\hat{L}^{\dag})e^{\mathcal{L}_0\tau}(\hat{S}^x\hat{\rho}_{\rm ss} + \hat{\rho}_{\rm ss}\hat{S}^x)\Big), 
\end{equation}
while for $\tau<0$ we have
\begin{equation}
     \begin{aligned}
     \frac{1}{2}\Big\langle\{\hat{I}(\tau),\hat{F}(0)\}\Big\rangle_{\rm ss} &= -\Big\langle\hat{b}_{\rm out}^{\dag}(\tau)\hat{S}^x(0)\Big\rangle_{\rm ss} - \Big\langle\hat{S}^x(0)\hat{b}_{\rm out}(\tau)\Big\rangle_{\rm ss} = -i\Big\langle\hat{L}^{\dag}(\tau)\hat{S}^x(0)\Big\rangle_{\rm ss} + i\Big\langle\hat{S}^x(0)\hat{L}(\tau)\Big\rangle_{\rm ss}\\
     &= \mathrm{Tr}\Big(\hat{S}^xe^{\mathcal{L}_0|\tau|}(i\hat{L}\hat{\rho}_{\rm ss} - i\hat{\rho}_{\rm ss}\hat{L}^{\dag})\Big),
     \end{aligned}
\end{equation}
leading to
\begin{equation}
    S_{IF}(\nu) = \int_0^{\infty}d\tau e^{-i\nu \tau}\mathrm{Tr}\Big(i(\hat{L}-\hat{L}^{\dag})e^{\mathcal{L}_0\tau}\hat{K}_{F}\Big) + \int_0^{\infty}d\tau e^{i\nu \tau}\mathrm{Tr}\Big(\hat{S}^xe^{\mathcal{L}_0\tau}\hat{K}_{I}\Big).
    \label{eq:SIF}
\end{equation}
In the following, we would like to prove that 
\begin{equation}
    S_{IF}(\nu) = 0
\end{equation}
because our system has the following antiunitary symmetry: 
\begin{align}
    \hat{\Theta} = e^{-i\pi\hat{S}^z}\hat{K},
\end{align}
where $\hat{K}$ denotes complex conjugation in the $\hat{S}^z$ basis. 
Notice that $\hat{\Theta}\hat{S}^x\hat{\Theta}^{-1} = -\hat{S}^x$, $\hat{\Theta}\hat{S}^y\hat{\Theta}^{-1} = \hat{S}^y$,
leading to $\hat{\Theta}\hat{L}\hat{\Theta}^{-1} = -\hat{L}$, $\hat{\Theta}(\pm i\hat{S}^x)\hat{\Theta}^{-1} = \pm i\hat{S}^x$.
Therefore, the unperturbed Liouvillian $\mathcal{L}_0$ is unchanged under this antiunitary transformation, so uniqueness of the steady state implies that it is invariant, $\hat{\Theta}\hat{\rho}_{\rm ss}\hat{\Theta}^{-1} = \hat{\rho}_{\rm ss}$.
Consider now two Hermitian operators $\hat{A}$ and $\hat{B}$. 
If $\hat{\Theta}\hat{A}\hat{\Theta}^{-1} = \hat{A}$ and $\hat{\Theta}\hat{B}\hat{\Theta}^{-1} = -\hat{B}$ hold,
one can apply the antiunitary transformation to $\mathrm{Tr}(\hat{A}\hat{B})$, which is a real number for Hermitian operators and must satisfy $\mathrm{Tr}(\hat{A}\hat{B}) = \mathrm{Tr}(\hat{\Theta}\hat{A}\hat{\Theta}^{-1}\hat{\Theta}\hat{B}\hat{\Theta}^{-1}) = - \mathrm{Tr}(\hat{A}\hat{B})$.
Therefore, we have $\mathrm{Tr}(\hat{A}\hat{B}) = 0$.
We now apply this argument to Eq.~\eqref{eq:SIF}, for which one can easily show that $i(\hat{L}-\hat{L}^{\dag})$ is $\Theta$-even, $\hat{K}_F$ is $\Theta$-odd, $\hat{S}^x$ is $\Theta$-odd, and $\hat{K}^I$ is $\Theta$-even, and Lindbladian evolution preserves this symmetry. This leads to $S_{IF}(\nu)=0$.

\subsection{Spectral densities for pure steady states}
One can tune $\omega_{\rm fixed}$ such that the unperturbed Lindbladian $\mathcal{L}_0$ has a pure steady-state solution. Based on Eq.~(\ref{eq:condition}), this is to choose the value of $\omega_{\rm fixed}$ such that
\begin{equation}
    \frac{N\omega_{\rm fixed}}{2\Gamma\sqrt{1-e^{-4r}}} = m,
\end{equation}
where $m$ takes integer values for even $N$, and half-integer values for odd $N$, with $|m|\leq N/2$.
For even $N$, one can simply choose $m = 0$.
For odd $N$, we instead choose $m = \pm 1/2$.
Based on the discussions in the previous sections, for a pure steady-state solution $|\psi_{\rm ss}\rangle$, we have $\hat{K}_{I}=0$, leading to 
\begin{equation}
    S_{II}(\nu) = 1.
\end{equation}
In the following, we focus on the derivation of $\chi_{IF}(\nu)$ and $S_{FF}(\nu)$. Using the fact that $\hat{\Sigma}|\psi_{\rm ss}\rangle = 0$ (see Eq.~(\ref{eq:Sigma})), one can define an unnormalized state as follows,
\begin{equation}
    |\phi\rangle = \hat{S}^x|\psi_{\rm ss}\rangle =\frac{e^r}{2}\hat{\Sigma}^{\dag}|\psi_{\rm ss}\rangle.
\end{equation}
Note that $\langle\phi|\psi_{\rm ss}\rangle=0$ due to $\langle\hat{S}^x\rangle_{\rm ss}=0$ derived in the previous sections. In terms of $|\phi\rangle$, we can rewrite $\hat{K}_{\chi}$ and $\hat{K}_F$ as
\begin{equation}
    \hat{K}_{\chi} = -i\Big(|\phi\rangle\langle\psi_{\rm ss}|-|\psi_{\rm ss}\rangle\langle\phi|\Big), \quad \hat{K}_{F} = \frac{1}{2}\Big(|\phi\rangle\langle\psi_{\rm ss}|+|\psi_{\rm ss}\rangle\langle\phi|\Big).
\end{equation}
Using the fact that
\begin{equation}
    \mathcal{L}_0 |\phi\rangle\langle\psi_{\rm ss}| = -\frac{\Gamma}{N}\hat{\Sigma}^{\dag}\hat{\Sigma}|\phi\rangle\langle\psi_{\rm ss}|, \quad \mathcal{L}_0 |\psi_{\rm ss}\rangle\langle\phi| = -\frac{\Gamma}{N}|\psi_{\rm ss}\rangle\langle\phi|\hat{\Sigma}^{\dag}\hat{\Sigma},
\end{equation}
we have (assuming $\tau\geq 0$)
\begin{equation}
    \begin{aligned}
    \chi_{IF}(\tau) = \mathrm{Tr}\Big(i(\hat{L}-\hat{L}^{\dag})e^{\mathcal{L}_0\tau}\hat{K}_{\chi}\Big) = 4e^{-r}\sqrt{\frac{2\Gamma}{N}} \langle\phi|e^{-\hat{\Sigma}^{\dag}\hat{\Sigma}(\Gamma\tau/N)}|\phi\rangle,
    \end{aligned}
\end{equation}
\begin{equation}
    \begin{aligned}
    C_{FF}(\tau) = \mathrm{Tr}\Big(\hat{S}^xe^{\mathcal{L}_0\tau}\hat{K}_{F}\Big) =\langle\phi|e^{-\hat{\Sigma}^{\dag}\hat{\Sigma}(\Gamma\tau/N)}|\phi\rangle.
    \end{aligned}
\end{equation}
If we define
\begin{equation}
    Z(\nu) = 4e^{-2r}\bigg\langle\phi\bigg|\bigg(\hat{\Sigma}^{\dag}\hat{\Sigma}+i\frac{\nu N}{\Gamma}\bigg)^{-1}_{\perp}\bigg|\phi\bigg\rangle = \bigg\langle\psi_{\rm ss}\bigg|\hat{\Sigma}\bigg(\hat{\Sigma}^{\dag}\hat{\Sigma}+i\frac{\nu N}{\Gamma}\bigg)^{-1}_{\perp}\hat{\Sigma}^{\dag}\bigg|\psi_{\rm ss}\bigg\rangle,
\end{equation}
we have
\begin{equation}
    \chi_{IF}(\nu) = e^{r}\sqrt{\frac{2N}{\Gamma}} Z(\nu), \quad S_{FF}(\nu) = e^{2r}\frac{N}{2\Gamma}\mathrm{Re} Z(\nu).
    \label{eq:evenzv}
\end{equation}
The notation $(\hat{O})^{-1}_{\perp}$ means taking the inverse of operator $\hat{O}$ in the vector space orthogonal to $|\psi_{\rm ss}\rangle$, which ensures that the inverse is well-defined for $\nu=0$, since $\hat{\Sigma}^{\dag}\hat{\Sigma}$ has an eigenvalue $0$ with the corresponding eigenvector $|\psi_{\rm ss}\rangle$.
The imprecision noise is thus given by
\begin{equation}
    S_{\rm imp}(\nu) = \frac{S_{II}(\nu)}{|\chi_{IF}(\nu)|^2} = \frac{e^{-2r}}{2}\frac{\Gamma}{N}\frac{1}{|Z(\nu)|^2},
\end{equation}
and the spectral uncertainty principle becomes
\begin{equation}
    S_{\rm imp}(\nu)S_{FF}(\nu) = \frac{1}{4}\frac{\mathrm{Re} Z(\nu)}{|Z(\nu)|^2} \geq \frac{1}{4}.
    \label{eq:spec_even}
\end{equation}

We can prove the inequality above in the following way: Consider the singular-value decomposition for $\hat{\Sigma}$,
\begin{equation}
    \hat{\Sigma} = \sum_{n=0}^Ns_{n}|u_{n}\rangle\langle v_{n}|,
    \label{eq:svd}
\end{equation}
where $s_n$ are the singular values (non-negative real numbers), $|u_{n}\rangle$ and $|v_{n}\rangle$ are the left and right singular vectors, respectively. They form two separate orthonormal bases. In this case, we have $s_0=0$, leading to $\hat{\Sigma}|v_0\rangle = 0$, $\hat{\Sigma}^{\dag}|u_0\rangle = 0$. Here, $|v_0\rangle$ is the pure steady state $|\psi_{\rm ss}\rangle$, and we also denote $|u_0\rangle$ by $|\tilde{\psi}_{\rm ss}\rangle$. Based on Eq.~(\ref{eq:svd}), we have
\begin{equation}
    \hat{\Sigma}\bigg(\hat{\Sigma}^{\dag}\hat{\Sigma}+i\frac{\nu N}{\Gamma}\bigg)^{-1}_{\perp}\hat{\Sigma}^{\dag} = \sum_{n>0} \frac{\lambda_n}{\lambda_n+i\nu}|u_n\rangle\langle u_n|,
\end{equation}
where $\lambda_n = \Gamma s_n^2/N$, leading to
\begin{equation}
    Z(\nu) = \sum_{n>0}|\langle u_n|\psi_{\rm ss}\rangle|^2\frac{\lambda_n}{\lambda_n+i\nu}.
    \label{eq:sing}
\end{equation}
We now apply the Cauchy-Schwarz inequality,
\begin{equation}
    \begin{aligned}
        |Z(\nu)|^2 &\leq \bigg(\sum_{n>0}|\langle u_n|\psi_{\rm ss}\rangle|^2\bigg)\bigg(\sum_{n>0}|\langle u_n|\psi_{\rm ss}\rangle|^2\bigg|\frac{\lambda_n}{\lambda_n+i\nu}\bigg|^2\bigg) = \bigg(\sum_{n>0}|\langle u_n|\psi_{\rm ss}\rangle|^2\bigg) \mathrm{Re}Z(\nu)\\
        &\leq \mathrm{Re}Z(\nu).
    \end{aligned}
\end{equation}
In the last step, we used $\sum_{n>0}|\langle u_n|\psi_{\rm ss}\rangle|^2\leq 1$. This completes the proof for Eq.~(\ref{eq:spec_even}).

In the following, we discuss the calculation of $Z(0)$. 
Based on Eq.~(\ref{eq:sing}), we have
\begin{equation}
    Z(0) = \sum_{n>0}|\langle u_n|\psi_{\rm ss}\rangle|^2 = 1 - |\langle\tilde{\psi}_{\rm ss}|\psi_{\rm ss}\rangle|^2.
\end{equation}
Notice that
\begin{equation}
    |\psi_{\rm ss}\rangle = \frac{1}{\sqrt{\mathcal{N}_m}}e^{\theta\hat{S}^z}|S^y=m\rangle, \quad |\tilde{\psi}_{\rm ss}\rangle = \frac{1}{\sqrt{\mathcal{N}_m}}e^{-\theta\hat{S}^z}|S^y=m\rangle,
\end{equation}
where $e^{2\theta}=\tanh(r)$ and $\mathcal{N}_m$ is the normalization constant given by Eq.~(\ref{eq:norm}). Considering $m = 0$ (even $N$) or $m = \pm 1/2$ (odd $N$) for large $N$ and $e^{2r}\gg 1$, we have
\begin{equation}
    Z(0) = 1 - \frac{1}{\mathcal{N}_m^2} \approx 1 - \frac{1}{\Big[I_0\Big(Ne^{-2r}\Big)\Big]^2}.
    \label{eq:z0}
\end{equation}
This result shows that when $Ne^{-2r}\gtrsim 1$, the deviation $1-Z(0)$ is exponentially suppressed as $Ne^{-2r}$ increases, which means we are exponentially close to the spectral bound. 
Based on Eq.~(\ref{eq:z0}), if we define $x=e^{-2r}$, one can obtain
\begin{equation}
    S_{\rm imp}(0) = \frac{e^{-2r}}{2}\frac{\Gamma}{N}\frac{1}{|Z(0)|^2} \approx \frac{\Gamma}{2N^2} \frac{Nx}{[1-(I_0(Nx))^{-2}]^2}. 
\end{equation}

We now discuss the case of $\nu\neq 0$. A reasonable approximation is to assume that $Z(\nu)$ is dominated by a single pole,
\begin{equation}
    Z(\nu) \approx \frac{Z(0)}{1+i\nu/\nu_c},
    \label{eq:zv}
\end{equation}
where $\nu_c$ is the effective bandwidth of our system. We evaluate $\nu_c$ in the following way: Notice that
\begin{equation}
    \chi_{IF}(\tau = 0^{+}) = 4e^{-r}\sqrt{\frac{2\Gamma}{N}}\langle \hat{S}^x\hat{S}^x\rangle_{\rm ss} = -2e^{r}\sqrt{\frac{2\Gamma}{N}}\langle\hat{S}^z\rangle_{\rm ss},
\end{equation}
\begin{equation}
    \frac{\chi_{IF}(\tau = 0^{+})+\chi_{IF}(\tau = 0^{-})}{2} = \int_{-\infty}^{\infty}\frac{d\nu}{2\pi} \chi_{IF}(\nu) = e^{r}\sqrt{\frac{2N}{\Gamma}} \int_{0}^{\infty}\frac{d\nu}{2\pi}\,2\mathrm{Re}Z(\nu) = \frac{1}{2}e^{r}\sqrt{\frac{2N}{\Gamma}}Z(0)\nu_c,
\end{equation}
leading to
\begin{equation}
    \frac{\nu_c}{\Gamma} = \frac{\langle\hat{S}^z\rangle_{\rm ss}}{-N/2}\frac{1}{Z(0)}\approx \frac{I_1(Nx)}{I_0(Nx)}\frac{1}{1-(I_0(Nx))^{-2}}.
\end{equation}
Note that we have $\nu_c\approx \Gamma$ for small $r$. One can also interpret $\nu_c$ as the relaxation rate of the system. Combining with the DC-limit calculation, we have
\begin{equation}
    S_{\rm imp}(\nu) \approx \frac{x}{2N}\bigg(\frac{\Gamma}{[1-(I_0(Nx))^{-2}]^2}+\frac{\nu^2}{\Gamma}\frac{[I_0(Nx)]^2}{[I_1(Nx)]^2}\bigg).
    \label{eq:evenN}
\end{equation}

\subsection{Waveform estimation error}
Here we consider sensing of the external waveform signal $\omega(t)$ in the observation window $t\in[-T/2,T/2]$, and focus on the long-time limit. Note that we shift the time origin to the midpoint of the observation record for convenience, mapping $[0,T]$ in the main text to $[-T/2,T/2]$. One can take the Fourier transform of the signal within the observation window,
\begin{equation}
    \omega(\nu) = \frac{1}{\sqrt{T}}\int_{-T/2}^{T/2}dt\, \omega(t) e^{-i\nu t}.
    \label{eq:finitefourier}
\end{equation}
One can apply the same Fourier transform to other time-domain functions. Assuming $\omega(t)$ is a weak signal, we can approximate the system response based on the linear-response theory for the steady state at $\omega_{\rm fixed}$,
\begin{equation}
    I(t) = \int_{-\infty}^{\infty}d\tau \chi_{IF}(\tau)\omega(t-\tau) + \xi(t),  
\end{equation}
where $I(t)$ is the measurement outcome for the homodyne current operator $\hat{I}(t)$ after subtracting its stationary mean, $\chi_{IF}(\tau)$ is the detector gain defined by Eq.~(\ref{eq:gain}), and $\xi(t)$ is the noise of the homodyne current.
In Fourier space, we have
\begin{equation}
    I(\nu) = \chi_{IF}(\nu)\omega(\nu) + \xi(\nu).
    \label{eq:6}
\end{equation}
Throughout this calculation, the signal response is retained to first order in $\omega(t)$, while the noise statistics are evaluated at the unperturbed operating point. Thus, the PSD of homodyne noise $S_{\xi\xi}(\nu) = \lim_{T\rightarrow\infty}E[|\xi(\nu)|^2]$ is equivalent to $S_{II}(\nu)$ at $\omega=\omega_{\rm fixed}$ discussed in previous subsections.
The waveform estimation error is defined as
\begin{equation}
    \epsilon_{\rm WF}^2 = \lim_{T\rightarrow\infty}\frac{1}{T}\int_{-T/2}^{T/2}dt\,\mathrm{E}\bigg[\Big|\omega(t)-\omega_{\rm est}(t)\Big|^2\bigg] = \int_{-\infty}^{\infty}\frac{d\nu}{2\pi} \lim_{T\rightarrow\infty}\mathrm{E}\bigg[\Big|\omega(\nu)-\omega_{\rm est}(\nu)\Big|^2\bigg],
    \label{eq:wferr}
\end{equation}
where $\omega_{\rm est}$ is the waveform estimator.
This relation is based on the Parseval-Plancherel identity of the Fourier transform. We consider an unknown waveform that is band limited to $|\nu|\leq\nu_B$ but otherwise arbitrary within the linear-response regime.
So we use the following linear estimator in the frequency domain,
\begin{equation}
    \omega_{\rm est}(\nu) = \begin{cases}
        I(\nu)/\chi_{IF}(\nu), \quad\, |\nu|\leq\nu_B,\\
        0, \qquad\qquad\qquad |\nu|>\nu_B.
    \end{cases} 
    \label{eq:8}
\end{equation}
In the long-time limit, this estimator is unbiased and minimizes the noise variance among linear estimators required to be unbiased for every waveform in the specified band.
Substituting Eqs.~\eqref{eq:6} and \eqref{eq:8} into Eq.~\eqref{eq:wferr} gives
\begin{equation}
    \epsilon_{\rm WF}^2 = 2\int_0^{\nu_B}\frac{d\nu}{2\pi}S_{\rm imp}(\nu).
\end{equation}

For a stationary stochastic waveform with known power spectral density (PSD), this estimator also approaches the optimal linear Wiener estimator at high in-band signal-to-noise ratio. Considering the waveform PSD defined as $S_{\omega\omega}(\nu) =\lim_{T\rightarrow\infty}E[|\omega(\nu)|^2]$, the optimal linear Wiener filter is given by \cite{Oppenheim2017}
\begin{equation}
    \omega_{\rm est}^{\rm Wiener}(\nu)=\frac{S_{\omega\omega}(\nu)}{S_{\omega\omega}(\nu)+S_{\rm imp}(\nu)}\frac{I(\nu)}{\chi_{IF}(\nu)}.
\end{equation}
If $S_{\omega\omega}(\nu)\gg S_{\rm imp}(\nu)$ for $|\nu|\leq\nu_B$ (high in-band signal-to-noise ratio), one can obtain $\omega_{\rm est}^{\rm Wiener}(\nu)\approx \omega_{\rm est}(\nu)$.

In the following, we would like to derive a lower bound on the waveform estimation error $\epsilon_{\rm WF}^2$ for general collective linear-response spin sensors. Based on Eq.~(\ref{eq:sup}), we have
\begin{equation}
    \epsilon_{\rm WF}^2 \geq 2\int_0^{\nu_B}\frac{d\nu}{2\pi}\frac{1}{4S_{FF}(\nu)}.
\end{equation}
If the detector's input operator $\hat{F}$ is a collective spin operator, e.g. $\hat{F}=\hat{S}^x$ used in our analysis, then
\begin{equation}
    C_{FF}(\tau = 0) = \mathrm{Var}(\hat{S}^x)_{\rm ss} = \int_{-\infty}^{\infty}\frac{d\nu}{2\pi} S_{FF}(\nu).
\end{equation}
We now apply the Cauchy-Schwarz inequality,
\begin{equation}
    \epsilon_{\rm WF}^2 \mathrm{Var}(\hat{S}^x)_{\rm ss} \geq \int_{-\nu_B}^{\nu_B}\frac{d\nu}{2\pi}\frac{1}{4S_{FF}(\nu)}\int_{-\nu_B}^{\nu_B}\frac{d\nu}{2\pi}S_{FF}(\nu) \geq \frac{\nu_B^2}{4\pi^2}, 
\end{equation}
which gives
\begin{equation}
    \epsilon_{\rm WF}^2 \geq \frac{\nu_B^2}{4\pi^2}\frac{1}{\mathrm{Var}(\hat{S}^x)_{\rm ss}}\geq \frac{\nu_B^2}{\pi^2N^2}.
    \label{eq:waveformHL}
\end{equation}
We refer to Eq.~(\ref{eq:waveformHL}) as the linear-response waveform Heisenberg limit (HL) for collective spin sensors. No special form of the Lindbladian or steady state is required within these derivations.

\begin{figure}[t]
    \centering
    \includegraphics[width=0.6\textwidth]{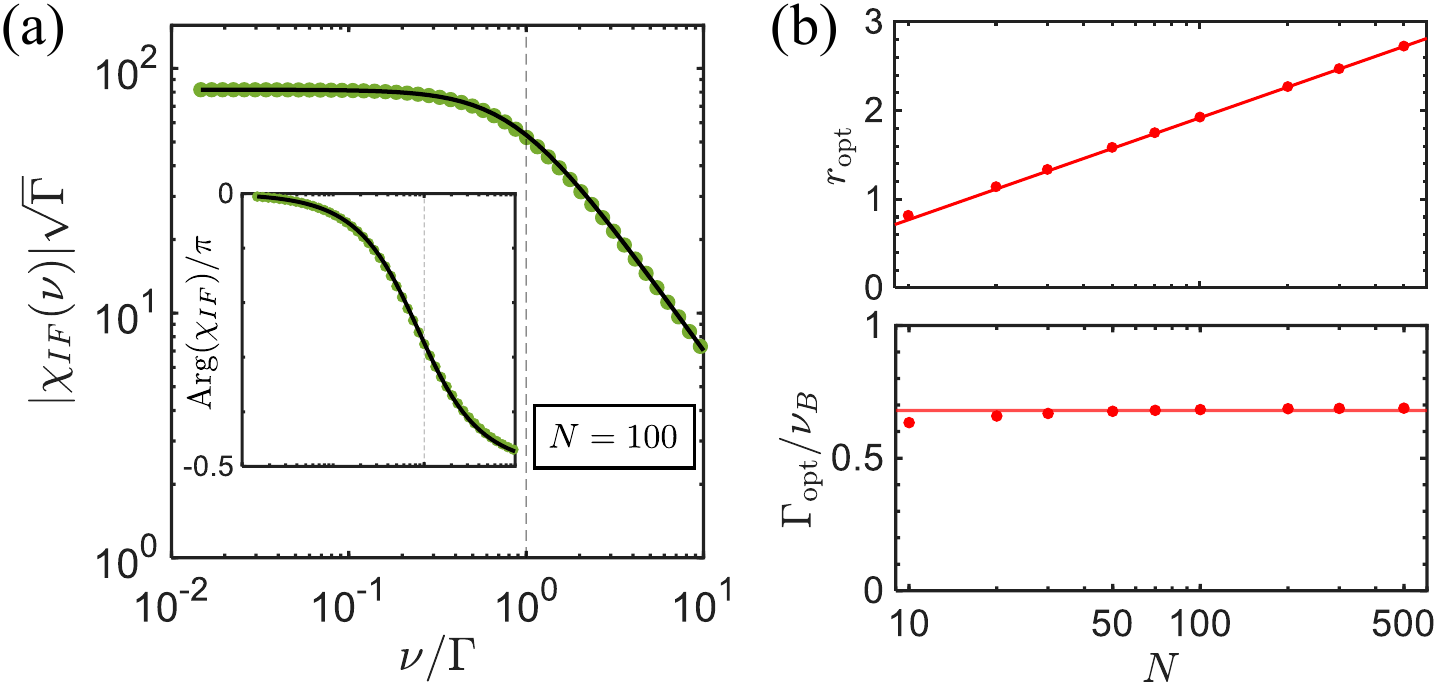}
    \caption{Comparison of analytical results (lines) with exact numerical calculations (points) for sensing of a weak broadband waveform. (a) The detector gain $\chi_{IF}(\nu)$ as a function of frequency $\nu$. The main figure shows the amplitude and the inset shows the phase. The green points are exact numerical results, and the solid lines are the single-pole approximation (see Eq.~(\ref{eq:zv})). We choose $r=r_{\rm opt}=1.9274$ with $N=100$. (b) Optimal choice of system parameters $r_{\rm opt}$ (upper panel) and $\Gamma_{\rm opt}$ (bottom panel) as a function of atom number $N$. Analytical results are in Eqs.~(\ref{eq:gammaopteven})-(\ref{eq:wfopt}).}
    \label{fig:supp2}
\end{figure}

We now estimate the optimal achievable waveform estimation error $\epsilon_{\rm WF}^2$ by measuring homodyne current $I(t)$ in our system.
Based on Eq.~(\ref{eq:evenN}), one can first perform the integration over $\nu$, which gives
\begin{equation}
    \begin{aligned}
    \epsilon_{\rm WF}^2 \approx \frac{x\nu_B}{2\pi N}\bigg(\frac{\Gamma}{[1-(I_0(Nx))^{-2}]^2}+\frac{\nu_B^2}{3\Gamma}\frac{[I_0(Nx)]^2}{[I_1(Nx)]^2}\bigg).
    \end{aligned}
\end{equation}
We then optimize $\Gamma$, leading to
\begin{equation}
    \inf_{\Gamma}\epsilon_{\rm WF}^2 \approx \nu_B^2\frac{x}{\sqrt{3}\pi N}\frac{I_0(Nx)}{I_1(Nx)}\frac{1}{1-[I_0(Nx)]^{-2}},
\end{equation}
which is achieved at
\begin{equation}
    \frac{\Gamma}{\nu_B} = \frac{1}{\sqrt{3}}\frac{I_0(Nx)}{I_1(Nx)}\bigg(1-[I_0(Nx)]^{-2}\bigg).
    \label{eq:gammaopteven}
\end{equation}
We further optimize $x$, leading to
\begin{equation}
    \frac{\partial}{\partial x} \inf_{\Gamma}\epsilon_{\rm WF}^2= 0 \quad\Rightarrow\quad Nx_{\rm opt} = 2.15385,
    \label{eq:ropteven}
\end{equation}
which gives
\begin{equation}
    \epsilon_{\rm WF,opt}^2 = \inf_{r,\Gamma}\epsilon_{\rm WF}^2 \approx 0.65\frac{\nu_B^2}{N^2},
    \label{eq:wfopt}
\end{equation}
with $\Gamma/\nu_B = 0.68$.

Finally, we estimate the quantum Cramér–Rao bound (QCRB) for the waveform estimation error $\epsilon_{\rm WF}^2$ in our system, 
\begin{equation}
    \epsilon_{\rm WF,QCRB}^2 = 2\int_0^{\nu_B}\frac{d\nu}{2\pi}\frac{1}{4S_{FF}(\nu)}.
\end{equation}
Compared to the waveform Heisenberg limit (HL) in Eq.~(\ref{eq:waveformHL}), in the following we optimize specifically for our system parameters.
For a pure steady state, one can use the single-pole approximation for finite frequency in Eq.~(\ref{eq:zv}), and substitute it into Eq.~(\ref{eq:evenzv}), which gives
\begin{equation}
    S_{FF}(\nu) \approx S_{FF}(\nu = 0)\frac{1}{1+\nu^2/\nu_c^2}.
\end{equation}
Using 
\begin{equation}
    C_{FF}(\tau = 0) = \langle\hat{S}^x\hat{S}^x\rangle_{\rm ss} = \int_{-\infty}^{\infty}\frac{d\nu}{2\pi} S_{FF}(\nu) = \frac{1}{2}\nu_c S_{FF}(\nu = 0),
\end{equation}
one can obtain
\begin{equation}
    \epsilon_{\rm WF,QCRB}^2 \approx \frac{\nu_B}{8\pi\langle\hat{S}^x\hat{S}^x\rangle_{\rm ss}}\bigg(\nu_c+\frac{\nu_B^2}{3\nu_c}\bigg).
\end{equation}
Since $\nu_c\propto \Gamma$, we can directly optimize $\nu_c$, leading to
\begin{equation}
    \inf_{\Gamma}\epsilon_{\rm WF,QCRB}^2 \approx \frac{\nu_B^2}{4\pi\sqrt{3}\langle\hat{S}^x\hat{S}^x\rangle_{\rm ss}},
\end{equation}
which is achieved at $\nu_c = \nu_B/\sqrt{3}$. Notice that $\sup_r \langle\hat{S}^x\hat{S}^x\rangle_{\rm ss} = [N(N+2)-4m^2]/8$, which can be achieved at $r\rightarrow\infty$.
Considering $m = 0$ (even $N$) or $m = \pm 1/2$ (odd $N$) in the large-$N$ limit, we thus have
\begin{equation}
    \inf_{r,\Gamma}\epsilon_{\rm WF,QCRB}^2 \approx \frac{2\nu_B^2}{\sqrt{3}\,\pi N^2}.
\end{equation}

\bibliography{reference}